\documentclass[11pt]{article} 
\usepackage[margin=1in]{geometry} 
\usepackage{amsmath, amssymb, amsthm} 
\usepackage{mathrsfs}
\usepackage{bbm} 
\usepackage{hyperref} 
\usepackage[dvipsnames]{xcolor} 
\usepackage{dsfont} 
\usepackage{natbib}
\usepackage{tikz}
\usetikzlibrary{arrows.meta,positioning,shapes,calc}
\usepackage{array}
\usepackage{colortbl}

\definecolor{headerblue}{RGB}{70,120,180}
\definecolor{missingred}{RGB}{220,80,80}
\definecolor{imputedorange}{RGB}{255,140,80}
\definecolor{predictgreen}{RGB}{120,200,120}

\usetikzlibrary{arrows.meta}
\definecolor{ink}{HTML}{1F3A5F}
\definecolor{b1}{HTML}{EAF1F8}\definecolor{b2}{HTML}{D3E2F0}\definecolor{b3}{HTML}{B7CFE6}
\definecolor{red2}{HTML}{A93226}\definecolor{fillr}{HTML}{FBEDEB}\definecolor{grey2}{HTML}{555555}

\usepackage{enumitem}
\usepackage{comment}

\usepackage{thmtools, thm-restate}
\makeatletter
\@ifundefined{newcounteralias}{}{%
  \renewcommand\thmt@autorefsetup{\@xa\def\csname\thmt@envname autorefname\@xa\endcsname\@xa{\thmt@thmname}}%
}
\makeatother

\usepackage{subcaption} 
\usepackage[bb=libus]{mathalpha}

\usepackage{float}

\newcommand{\densityspace}{\mathcal{D}}
\newcommand{\densityspacemodel}{\mathcal{P}}

\newcommand{\Solutionspace}{\mathcal{P}_{\star}}

\newcommand{\numberthis}{\refstepcounter{equation}\tag{\theequation}}

\usepackage[textwidth=3cm]{todonotes}

\newcommand{\PMmxm}{\ensuremath{{\mathbb{P}\left(M=m \mid X^{(m)}=x^{(m)}\right)}}}
\newcommand{\PMzerox}{\ensuremath{{\mathbb{P}\left(M=0 \mid X=x\right)}}}

\newcommand{\E}{\ensuremath{{\mathbb E}}}
\newcommand{\R}{\ensuremath{{\mathbb R}}}
\newcommand{\Prob}{\ensuremath{{\mathbb P}}}

\newcommand{\Pjoint}{\ensuremath{\mathbb{P}_0}}

\newcommand{\He}{\ensuremath{\textnormal{H}}}

\newtheorem{thm}{Theorem}[section] 
\newtheorem{asm}{Assumption}[section] 
 
\newtheorem{lemma}[thm]{Lemma} 
\newtheorem{dfn}{Definition}[section]

\theoremstyle{remark}

\title{ A missing guarantee for MICE: population-level convergence with nonparametric conditionals}
\author{Yating Zou$^1$, Jeffrey Näf$^2$ \vspace{0.2cm} \\
        $ ^1$ University of North Carolina at Chapel Hill  \vspace{0.1cm}\\
$ ^2$ Research Institute for Statistics and Information Science,\\
        University of Geneva\\
}

\begin{document}
\maketitle


\begin{abstract}
The multiple imputation by chained equations (MICE) methodology, supplied with nonparametric conditionals, is one of the most widely used approaches to handle missing values in real-data analysis. 
Despite its empirical success, two fundamental questions remain open: \textit{when is nonparametric MICE guaranteed to converge, and what does it converge to?}
Some have justified convergence by describing MICE as a Gibbs algorithm, but this argument is not valid: for MICE, updates are nonlinear and have to be re-computed at each step, and there is no known target for the algorithm to converge to. 
We instead formalize MICE as the iteration of a self-map on the set of complete-data distributions
compatible with the observed data. We then show that MICE, although not derived from any likelihood, implicitly
targets the same ignoring maximum likelihood problem as the EM algorithm.
This allows us to establish, at the population level, that 
(1) MICE converges under mild regularity conditions on the imputed conditionals; 
(2) it converges to the (unique) MAR representation of the observed-data distribution; and
(3) if, additionally, the missingness is MAR-like, a class that includes general MAR and certain MNAR mechanisms, the limit recovers the true complete-data density.
\end{abstract}

\section{Introduction}

Missing values are a pervasive issue in most any data analysis. To address this, ``imputation'', where the missing values are filled in a way that should recover the complete-data distribution from the observed data, is a widely used tool. Of the myriad of imputation methods developed over the last two decades, the multiple imputation by chain equations (MICE) methodology has been one of the most successful and widely used tools.\footnote{The paper associated to the MICE \textsf{R} package \citep{mice} has been cited over 27'000 times and the package itself has been downloaded more than eight million times according to CRAN.} 
In particular, recent benchmarks show that, in terms of distributional discrepancy between imputed and complete data, nonparametric MICE methods such as \texttt{mice$\_$rf} and \texttt{mice$\_$cart} tend to perform remarkably well, even compared to much more recent competitors (see e.g., \cite{awesomebenchmarkingpaper, OneBenchmarktorulethemall}). This is true under the classical missing at random (MAR) assumption, and, surprisingly, even under certain missing not at random (MNAR) examples.

MICE, as studied in this paper, starts from an initial imputation and then iteratively updates each variable $X_j$ by learning the conditional distribution of $X_j$ given all other variables, where it is observed, and then updates the imputation of $X_j$ by drawing from the learned conditional distribution. This is a rather ad-hoc approach, and, despite the empirical success of this method, surprisingly little is understood about the convergence of the algorithm. Instead, MICE is usually compared to a Gibbs sampler, and it is simply stated that ``MICE works under MAR''. However, as our formalization shows, Gibbs convergence arguments cannot directly be used to establish convergence of MICE. Contrary to the Gibbs sampler, the imputation kernels change in each iteration, the target distribution is never defined explicitly, and the update is non-linear in the current distribution. Moreover, even if MICE converges, it is not obvious whether MICE identifies the true complete-data distribution under MAR,as discussed in \cite{näf2024goodimputationmarmissingness}. MICE is an ``ignoring'' approach that does not model the missingness mechanism. Although the ignoring approach can identify the correct distribution under MAR when it is connected to minimization of the Kullback-Leibler (KL) divergence \cite{Takai2013, MIRI, FLOWGEM, MLE}, it is not straightforward to see why this should hold for MICE. Indeed, MICE requires conditional distributions to be learned in one pattern to impute in other patterns. This requires assumptions about how conditional distribution change over patterns, sometimes also called ``donor-based'' identifying restrictions \cite{nonparametricpmm, yang2025markov}, related to ``pattern mixture models'' (\cite{rubin_pmm}). These assumptions are usually more stringent than, or at least different from, MAR, see, e.g., \cite{nonparametricpmm, yang2025markov, emputation}. Crucially, in these papers the approach needs to be adapted according to which assumption is presumably true. \cite{näf2024goodimputationmarmissingness} discuss these difficulties for MICE and provide an identification result, essentially showing that the true distribution is one stationary point of MICE under MAR. However, since they assume that the algorithm already starts from the correct distribution, this is a rather simple identification result that leaves many questions open. 

In this paper, we study the population nonparametric MICE algorithm under general MNAR missingness. By \textit{population} we mean there is no sample variation; by \textit{nonparametric} we mean we place no restrictions on the form of the conditional distributions used for imputation. We first properly define a population version of MICE that is amenable to theoretical analysis. Crucially, this population MICE illustrates that the comparison to Gibbs sampling does not withstand scrutiny. Instead of relying on standard sampling results, we show that each step of the MICE algorithm increases the conditional entropy between the data ($X$) and the patterns ($M$), which is directly related to the minimization of the average KL divergence over patterns. This connects MICE to (implicit) maximum likelihood optimization and also to methods using conditional entropy maximization \citep{MIRI}. We then use this to characterize the a.s. unique fix point of the MICE algorithm as exactly the ``MAR representation'' of the MNAR distribution. Finally, we give sufficient conditions on the transition probabilities to guarantee convergence to this fixed point. Figure \ref{fig:mice-limit} summarizes these findings and the characterization of MICE convergence.

Our findings have several important implications. First, it shows that MICE essentially iteratively solves the same problem as (nonparametric) ignoring maximum likelihood estimation. Following \cite{MLE}, this shows that the MICE algorithm converges to the true complete-data distribution even under a condition strictly weaker than MAR. This condition was originally discussed in \cite{kano2014likelihood}, rediscovered in \cite{MLE} and further analyzed in \cite{morikawa2026ignorability}. Following \cite{MLE} we refer to this condition as ``MAR-like'' to emphasize that it includes MAR, as well as ``MAR-like MNAR'' mechanisms. Second, even if MAR-like does not hold, it is possible to obtain upper bounds on the Hellinger distance between the true and limiting distributions, depending on the measure of deviation from MAR-like MNAR as developed in \cite{MLE}. While these bounds are often loose, they also show that if the deviation from MAR-like is ``small'', it is possible to bound the error. Third, these considerations also connect MICE to other well-performing (MAR) methods. For instance, \cite{FLOWGEM} minimizes the same expected KL divergence through a Wasserstein gradient flow-based approach. Since this needs a starting sample, the authors used MICE as an ad-hoc way to obtain such a starting point. Our results show that this is sensible as both methods target the same problem.  Finally, our characterization of the population MICE and the sufficient conditions needed for its convergence reveal practical insights into when MICE is successful. In summary, our theory suggests that MICE paired with a strong distributional estimation method is able to perform the KL-divergence minimization, or equivalently likelihood maximization, that is so crucial for MAR, without an explicit likelihood. At the population level, it converges under mild conditions of the conditionals and even under MNAR, as long as the MAR representation exists. Our simulation study, though limited, provides some hints that in practice the algorithm converges rather quickly, giving further credence to the low number of iterations usually employed in MICE.

The paper proceeds as follows: Sections \ref{Sec:NotationMICE} and \ref{Sec:Related} introduce notation and basic assumptions, formally introduce the population MICE algorithm, and discuss related literature. Section \ref{Sec:Main} contains our main results; casting MICE as an entropy maximization algorithm, characterizing its fixed points, and giving sufficient conditions for convergence. Section \ref{sec:Sim} illustrates the theoretical results with a small simulation study and Section \ref{seq:Discussion} concludes. Section \ref{sec:AI} briefly discusses our limited use of AI. Proofs and additional simulation results can be found in the supplementary material. Code for replication of the experiments can be found on \url{https://github.com/JeffNaef/MICE}.



\subsection{Notation and the population MICE Algorithm}\label{Sec:NotationMICE}



Throughout `:=' will be used to emphasize definition. For $j=1,\dots,d$, let $(\mathcal{X}_j,\rho_j)$ be a compact metric space equipped with a Borel probability measure $\mu_j$: we consider here the normalized counting measure if $\mathcal{X}_j$ is finite, and the normalized Lebesgue measure if $\mathcal{X}_j$ is a compact interval. Then $\mathcal{X}:=\mathcal{X}_1\times\cdots\times\mathcal{X}_d$ is compact. We denote by $\mathcal{D}$ the set of all densities with respect to $\mu:=\bigotimes_{j} \mu_j$ on $\mathcal{X}$. The observed data is $(X^{(M)}, M)$, where
\bigskip
\begin{itemize}[nosep]
    \item $X$ is a random vector taking values in $\mathcal{X}$ with realized values $x \in \mathcal{X}$.
    \item $M$ is the random binary masks with:
    \[
        M_j = 
        \begin{cases}
        0 & \text{if the } j\text{-th component of } X \text{ is observed}, \\
        1 & \text{if the } j\text{-th component of } X \text{ is missing},
        \end{cases}
    \]
    and observations $m \in \{0,1\}^d$.
    \item $X^{(M)}/ X^{(m)}$ the restriction of $X$ to its observed components, while $X^{(\bar{M})}/ X^{(\bar{m})}$ is the restriction to its missing components.
    \item $(X, M) \sim \Pjoint$ with density $\mathbbm{p}_0$, and $X \sim P_0$ with density $p_0 \in \mathcal{D}$. We also use $\Prob_{X \mid M}$ to denote the distribution of $X \mid M$.
    \item For any density $p \in \mathcal{D}$, we denote $p^{(m)}(x^{(m)}) := \int p(x) d\mu(x^{(\bar{m})})$, where $\mu^{(\bar m)} := \bigotimes_{j:\, m_j = 1} \mu_j$.
\end{itemize}
\bigskip

With these definitions, it is possible to define expectations such as
\[
\E_{\mathbbm{p}_0}[p(X^{(M)})]:=\sum_{m} \int p(x^{(m)}) \mathbbm{p}_0(x^{(m)}, m) d\mu (x).
\]
Throughout we assume that $p_0$ has full support on $\mathcal{X}$, or $p_0(x) > 0$ for $\mu$-a.e. $x$. Similarly, we assume positivity of the true propensity score:
\begin{asm}[Positivity of the propensity score]
\label{asm_positive_MDM}
    The propensity score $x\mapsto \PMzerox$ is bounded away from zero: there exists some constant $c_0 > 0$ such that for almost every $x \in \mathcal{X}$, we have $\PMzerox \geq c_0$.
\end{asm}

Moreover, we consider a generalization of MAR:

\begin{asm}[MAR-like, \cite{kano2014likelihood, MLE}]\label{def_MARlike}
        The true conditional distribution of $M$ given $X$ is called MAR-like, if \begin{align}\label{eq_MARlike}
    W(x) := \sum_{m \in \mathcal{M}} \PMmxm =1, \quad \mu \text{-a.e.} 
\end{align}
\end{asm}


We are now ready to introduce the population MICE algorithm. Starting from an initial guess, MICE imputes one variable at a time and loops through the data multiple times until the chain appears to have stabilized. This iterative structure makes MICE act as an operator on the space of densities. Hence convergence of MICE becomes a problem of characterizing fixed points of the operator, when applied to some initial guess a large number of times. Let $\mathcal{P}_{X,M}$ be the set of probability densities $\mathbbm{p}$ on $\mathcal{X}\times\{0,1\}^d$ with respect to $\mu\otimes\#$. Consider the space $(\mathcal{S}, \mathrm{TV})$ where 
\begin{align*}
  \mathcal{S}
  &=\left\{\mathbbm{p}\in\mathcal{P}_{X,M}:\
  \mathbbm{p}(x^{(m)},m)=\mathbbm{p}_0(x^{(m)},m)\ \text{for all } m,\
  \mu\text{-a.e.}\right\}, \\
  \mathrm{TV}(\mathbbm{p},\mathbbm{p}')
  &=\frac{1}{2}\sum_{m}\int\bigl|\mathbbm{p}(x,m)-\mathbbm{p}'(x,m)\bigr|\,d\mu(x),
\end{align*}
where $\mathrm{TV}$ the total variation metric, and $\mathcal{S}$ the set of completions of $\mathbbm{p}_0$. 
Note that $\mathcal{S}$ is a space characterized by $(X^{(M)
}, M)$. Regardless of the conditional models used, MICE always stays within it as it never alters the observed data.

We build up the definition step-by-step:
\begin{dfn}[Population MICE]\label{def:mice}
Suppose that positivity (Assumption \ref{asm_positive_MDM}) holds. For $\mathbbm{p}\in\mathcal{S}$ and $j\in\{1,\dots,d\}$, let
\[
  \mathbbm{p}_{-j}(x_{-j},m) := \int\mathbbm{p}(x,m)\,d\mu_j(x_j).
\]

\emph{(i) Imputation kernel.} For $\mu$-a.e.\ $x$, define the transition kernel
\[
  \mathbbm{p}_j\bigl(x_j \mid x_{-j},\, M_j=0\bigr)
  := \frac{\sum_{m:\,m_j=0}\mathbbm{p}(x,m)}
        {\sum_{m:\,m_j=0}\mathbbm{p}_{-j}(x_{-j},m)}.
\]
Positivity is used here to make the denominator positive for $\mu$-a.e.\ $x$, and $\int \mathbbm{p}_j\bigl(x_j \mid x_{-j},\, M_j=0\bigr)\, d\mu_j(x_j) = 1$, so the kernel is well-defined.

\emph{(ii) One-coordinate operator.} One coordinate step of MICE can be defined as the operator $\Phi_j:\mathcal{S}\to\mathcal{S}$ given by
\begin{align}\label{def:Phi}
  (\Phi_j\mathbbm{p})(x,m) :=
  \begin{cases}
    \mathbbm{p}(x,m), & m_j=0,\\[2pt]
    \mathbbm{p}_j\bigl(x_j \mid x_{-j},\, M_j=0\bigr)\,
    \mathbbm{p}_{-j}(x_{-j},m), & m_j=1.
  \end{cases}
\end{align}

\emph{(iii) Iteration operator.} One iteration of MICE is one sweep through all coordinates of $X$, that is, the operator
\[
  \Phi:=\Phi_d\circ\cdots\circ\Phi_1:\mathcal{S}\to\mathcal{S}.
\]
Given an initialization $\mathbbm{p}^{t=0}\in\mathcal{S}$, MICE generates the sequence
\[
  \mathbbm{p}^t := \Phi\,\mathbbm{p}^{t-1} = \Phi^{\circ t}\,\mathbbm{p}^{t=0}, \qquad t=1,2,\dots,
\]
where $\Phi^{\circ t}$ denotes $\Phi$ applied $t$ times. Within iteration $t$, we write $\mathbbm{p}^t_{j=0}:=\mathbbm{p}^{t-1}$ and $\mathbbm{p}^t_j:=\Phi_j\,\mathbbm{p}^t_{j-1}$ for $j=1,\dots,d$, so that $\mathbbm{p}^t=\mathbbm{p}^t_d$. 
We denote $\mathbbm{p}_\star$ as the fixed point of $\Phi$. That is,
\begin{align}
    \big\{\mathbbm{p}_\star \in \mathcal{S} \;:\; \Phi \mathbbm{p}_\star = \mathbbm{p}_\star \big\}.
\end{align}
We say that MICE \emph{converges} from $\mathbbm{p}^{t=0}$ if there exists $\mathbbm{p} \in \mathcal{S}$ such that $\mathrm{TV}(\Phi^{\circ t}\,\mathbbm{p}^{t=0},\mathbbm{p})\to 0$ as $t \to \infty$.
\end{dfn}


The step operator part resembles a Gibbs update and indeed MICE is frequently classified as a Gibbs algorithm. However, the target
distribution $p$ of a standard Gibbs sampler, though often hard to
sample from directly, is \textit{known}. The kernel $p(x_j\mid x_{-j})$ is the same at every iteration under Gibbs sampling and leaves $p$ invariant by construction in that updating a draw from $p$ gives another draw from $p$. Instead, MICE has no target to start with. At iteration $t$, its kernel $\mathbbm{p}^t_{j-1}(x_j\mid x_{-j},M_j=0)$ is a function of the current density $\mathbbm{p}^t_{j-1}$; the kernel changes as the imputations change. The operator $\Phi_j$ is therefore nonlinear in general, and the theory of convergence of Markov chains with a fixed kernel does not apply directly.

Often the initialization distribution randomly samples from each marginal to impute $X_j$ by $X_j \mid M_j=0$, that is
\begin{align}\label{eq:initial}
  \mathbbm{p}^{t=0}(x,m)=\mathbbm{p}_0(x^{(m)}, m) \cdot \prod_{j: m_j=1}  \mathbbm{p}_0(x_j\mid M_j=0).  
\end{align}
This is not the only way to initialize MICE, but we will adopt this common approach in our experiments.

\subsection{Related Literature}\label{Sec:Related}

Some theoretical results for MICE have been obtained in the parametric case, e.g. in \cite{MICE_Results, MICE_Results2}. These appear to be the closest works to ours in terms of the questions we aim to address. \cite{MICE_Results} show that the stationary distribution of MICE approaches that of a Gibbs sampler as the number of observations $n$ goes to infinity. However, this is shown \emph{assuming} that MICE has a unique stationary distribution, and this equivalence between MICE and Gibbs is only true in the limit. In particular, this does not answer when MICE converges. As mentioned, to establish convergence of the MICE algorithm itself the comparison with Gibbs does not appear fruitful. 
\cite{MICE_Results2} assume that each record has at most one missing variable and relate MICE with parametric conditional models to the maximum likelihood estimator (MLE) of a joint model. Their argument shows that the MLE is a fixed point of the limiting iteration, but still leaves open whether the iterates converge to it. 
Both papers discuss the important role of ``compatibility'', the assumption that there is a joint model whose conditional distributions are the specified (parametric) conditional models. This is less of a concern for flexible nonparametric models, and not needed in the population-level nonparametric setting considered here.

\cite{näf2024goodimputationmarmissingness} discusses the identification of $p_0(x_j \mid x_{-j})$ under MAR and show that $\mathbbm{p}_0(x_j \mid x_{-j}, M_j=0)=p_0(x_j \mid x_{-j})$. Their results can be interpreted as showing that $P_0$ is a fix point of the MICE algorithm under MAR, a first step in the direction of the results of the present paper. However, studying a one step iteration starting from the true distribution $\Pjoint$ is a rather simple identification result and leaves many questions open.

As such, to the best of our knowledge, the questions asked in this paper remain partially open in the parametric settings and have not been studied in the nonparametric setting, which is often the current practice. In particular, there is no formal theoretical characterization of the distribution to which MICE converges, and if what it converges to is the true complete-data distribution $P_0$.


Recent papers (re)discovered and used the connection between KL divergence minimization and MAR to derive theoretical results, \cite{MIRI, FLOWGEM, MLE}. Our paper connects to these results, in particular to \cite{MLE}, by showing that MICE converges to the MAR representation of $\Pjoint$. Through the notion of MAR representation our work also connects to earlier literature exploring testability of MAR, and more generally, Coarsening at Random (CAR), \cite{gill1997coarsening, robins1997nonresponse, cator2004testability}.

\section{Main Results}\label{Sec:Main}

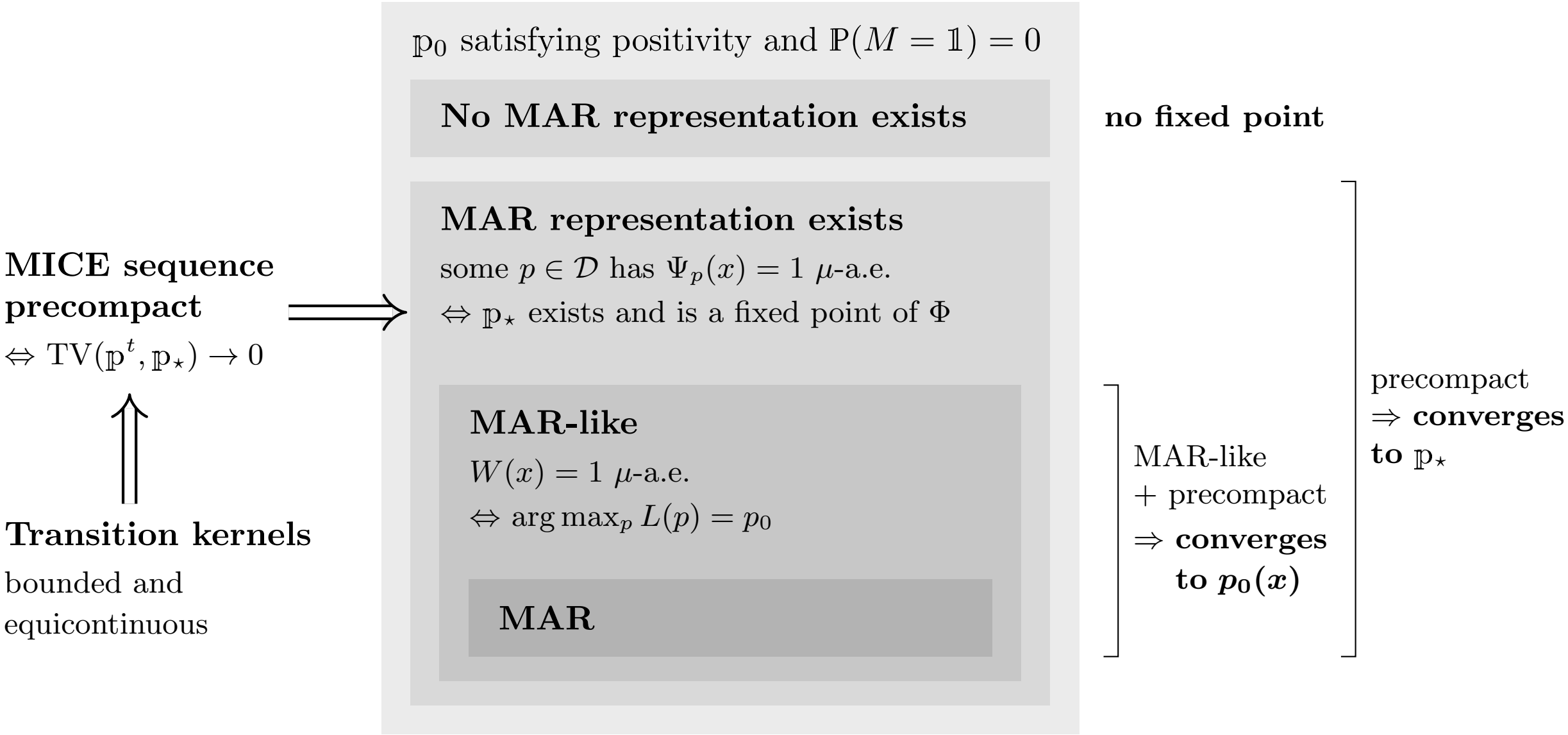
\begin{figure}[H]
\centering
\begin{tikzpicture}[
  every node/.style={inner sep=0pt,font=\footnotesize,align=left},
  strip/.style={anchor=north west},
  arr/.style={-{Implies},double,double distance=3pt,line width=.8pt,shorten >=1pt}]
\fill[black!8]  (4.5,.7) rectangle (11.7,8.25);
\fill[black!15] (4.8,6.65) rectangle (11.4,7.45);
\fill[black!15] (4.8,1) rectangle (11.4,6.4);
\fill[black!22] (5.1,1.25) rectangle (11.1,4.3);
\fill[black!30] (5.4,1.5) rectangle (10.8,2.3);
\node[anchor=base west] at (4.8,7.75)
  {{\small $\mathbbm{p}_0$ satisfying positivity and $\mathbb{P}(M=\mathbbm{1})=0$}};
\node[anchor=west] at (5.1,7.05) {{\small\textbf{No MAR representation exists}}};
\node[strip] at (5.1,6.15) {{\small\textbf{MAR representation exists}}\\[3pt]
  some $p\in\mathcal{D}$ has $\Psi_p(x)=1$ $\mu$-a.e.\\[2pt]
  $\Leftrightarrow$ $\mathbbm{p}_\star$ exists and is a fixed point of $\Phi$};
\node[strip] at (5.4,4.05) {{\small\textbf{MAR-like}}\\[3pt]
  $W(x)=1$ $\mu$-a.e.\\[2pt]
  $\Leftrightarrow$ $\arg\max_p L(p) = p_0$};
\node[anchor=west] at (5.7,1.9) {{\small\textbf{MAR}}};
\node[anchor=west] at (11.95,7.05) {\textbf{no fixed point}};
\draw (11.95,4.3)--(12.1,4.3)--(12.1,1.5)--(11.95,1.5);
\node[anchor=west] at (12.25,2.9) {MAR-like \\ $+$ precompact \\[2pt]
  $\Rightarrow$ \textbf{converges}\\[1pt]\phantom{$\Rightarrow$ }\textbf{to} $\boldsymbol{p_0(x)}$};
\draw (14.4,6.4)--(14.55,6.4)--(14.55,1.5)--(14.4,1.5);
\node[anchor=west] at (14.7,3.95) {
precompact\\
$\Rightarrow$ \textbf{converges}\\
\textbf{to} $\mathbbm{p}_{\star}$};
\node[anchor=west] (pc) at (.6,5.05) {{\small\textbf{MICE sequence}}\\[1pt]{\small\textbf{precompact}}\\[3pt]
  $\Leftrightarrow$ $\mathrm{TV}(\mathbbm{p}^t,\mathbbm{p}_\star)\to0$};
\node[anchor=north west] (kr) at (.6,2.9) {{\small\textbf{Transition kernels}}\\[3pt]
  bounded and\\[1pt]equicontinuous};
\draw[arr] ([yshift=5pt]kr.north west -| 1.9,0)--([yshift=-5pt]pc.south west -| 1.9,0);
\draw[arr] ([xshift=4pt]pc.east)--(4.8,5.05);
\end{tikzpicture}
\caption{Characterization of the limiting behavior of MICE. Right hand side summarizes when MICE converges and to what. $\mathbbm{p}_0$ is the true density of $(X,M)$,  $\Psi_p(x)$ is defined in \eqref{eq:psidef}, $L(p)$ in \eqref{eq:L}, $W(x)$ in \eqref{eq_MARlike}. $\mathbb{P}(M=\mathbbm{1})=0$ encodes that every observation has at least one variable observed, the only restriction placed on the possible patterns.}
\label{fig:mice-limit}
\end{figure}

Our answer to the question of \textit{`when does MICE converge, and is the convergence point the true complete-data density?'} is summarized in Figure~\ref{fig:mice-limit}. In the following subsections we will gradually unpack our arguments.

\subsection{MICE as Conditional Entropy Maximization}

It is known that the so-called ignoring maximum likelihood estimator (MLE) is known to be consistent under general non-monotone MAR, even in a nonparametric setting \cite{Rubin_Inferenceandmissing, Takai2013, MLE}, without needing to model the missing mechanism.
Specifically, for some $\densityspacemodel \subset \mathcal{D}$ it solves
\begin{equation}
  \Solutionspace =\arg\max_{p \in \densityspacemodel} L(p), 
  \quad  \text{where }\;
  L(p)= \mathbb{E}_{\mathbbm{p}_0}\bigl[\log p^{(M)}(X^{(M)})\bigr],\label{eq:L}
\end{equation}
which is equivalent to minimizing the adapted KL divergence $ \widetilde{\operatorname{KL}}(P_0\,\|\,P)$ introduced in \cite{Bayes}, as 
\begin{equation}\label{eq:KL_L}
  \widetilde{\operatorname{KL}}(P_0\,\|\,P)
  :=\mathbb{E}_{\mathbbm{p}_0}\Bigl[\log\frac{p_0^{(M)}\bigl(X^{(M)}\bigr)}{p^{(M)}\bigl(X^{(M)}\bigr)}\Bigr]
  =L(p_0)-L(p).
\end{equation}

Interestingly, this MLE problem is also equivalent to several other problems. 
For $\mathbbm{p}\in\mathcal{S}$ and a density $p$ on $\mathcal{X}$,
denote the pattern-averaged KL divergence, entropy, conditional entropy, mutual information, and ELBO as
\begin{align*}
  \mathbb{E}\Bigl[\operatorname{KL}\bigl(\mathbb{P}^{(M)}_{X\mid M}\,\big\|\,P^{(M)}\bigr)\Bigr]
  &:=\mathbb{E}_{\mathbbm{p}_0}\Bigl[\log\frac{\mathbbm{p}_0(X^{(M)}\mid M)}{p^{(M)}(X^{(M)})}\Bigr], \\
  \mathcal{H}_{\mathbbm{p}}(M)
  &:=-\mathbb{E}_{\mathbbm{p}}\bigl[\log\mathbbm{p}(M)\bigr],\\
  \mathcal{H}_{\mathbbm{p}}(M\mid X)
  &:=-\mathbb{E}_{\mathbbm{p}}\bigl[\log\mathbbm{p}(M\mid X)\bigr],\\
  I_{\mathbbm{p}}(X;M)
  &:=\mathbb{E}_{\mathbbm{p}}\Bigl[\log\frac{\mathbbm{p}(M\mid X)}{\mathbbm{p}(M)}\Bigr]
   =\mathcal{H}_{\mathbbm{p}}(M)-\mathcal{H}_{\mathbbm{p}}(M\mid X),\\
  \operatorname{ELBO}(\mathbbm{p},p)
  &:=\mathbb{E}_{\mathbbm{p}}\Bigl[\log\frac{p(X)}{\mathbbm{p}\bigl(X^{(\bar M)}\mid X^{(M)},M\bigr)}\Bigr].
\end{align*}

Then we have the following equivalence:
\begin{restatable}{prop}{equivalence}
[Equivalent forms of the ignoring MLE]
\label{prop:equivalence}
    Assume that $\mathcal{H}_{\mathbbm{p}_0}(X^{(M)}\mid M)$ and $L(p_0)$ are finite. Then
    \begin{equation}
    \begin{aligned}\label{eq:problems}
    \min_{P}\mathbb{E}\Big[\mathrm{KL}\big(\mathbb{P}_{X\mid M}^{(M)}\,\|\,P^{(M)}\big)\Big]
    &= \mathbb{E}\Big[\mathrm{KL}\big(\mathbb{P}_{X\mid M}^{(M)}\,\|\,P_0^{(M)}\big)\Big] + \min_{P}\widetilde{\mathrm{KL}}(P_0\,\|\,P)\\
    &= -\mathcal{H}_{\mathbbm{p}_0}\big(X^{(M)}\mid M\big) - \max_{p} L(p)\\
    &= -\mathcal{H}_{\mathbbm{p}_0}\big(X^{(M)}\mid M\big) - \max_{\mathbbm{p},\,p}\mathrm{ELBO}(\mathbbm{p},p)\\
    &= \mathcal{H}_{\mathbbm{p}_0}(M) - \max_{\mathbbm{p}}\mathcal{H}_{\mathbbm{p}}(M\mid X)\\
    &= \min_{\mathbbm{p}} I_{\mathbbm{p}}(X;M),
    \end{aligned}
    \end{equation}
    where $\mathbbm{p}$ ranges over $\mathcal{S}$ and $p$ over all densities on $\mathcal{X}$, and $\min$ and $\max$ are read as $\inf$ and $\sup$ if they are not attained.
\end{restatable}

This equivalence provides several different ways to interpret the same problem. The KL objective shows that we're finding a model whose marginals on the observed coordinates are closest, in expected KL divergence, to the observed conditional laws $\mathbb{P}^{(M)}_{X\mid M}$. The fourth and last line both say that we are finding a joint distribution $\mathbbm{p}$ so that $X$ reveals the least amount of information about the missing patterns $M$. In other words, making $X$ and $M$ most independent of each other. 

This also gives rise to the justification for multiple kinds of algorithms, ranging from classical statistical methods to recent deep generative models. 
At the population level, they all target the same problem, so the characterization of its solutions in \cite{MLE} applies to them whenever $p$ is unrestricted ($\densityspacemodel=\densityspace$).  
An EM algorithm \citep{dempster1977maximum} solves the optimization problem through $\mathrm{ELBO}$, with the $E$ step fixing $p$ and solving the other, and the $M$ step the other way around. \cite{simkus2023variational} also targets $\max_p L(p)$ through a
lower bound on the $\mathrm{ELBO}$, and recent versions use diffusion models for $p$ \citep{rozet2024learning, kholkin2026impute}. MIWAE \citep{MIWAE} maximizes a related lower bound on $L(p)$, based on the latent space of a deep generative model. MIRI \citep{MIRI}, a rectified flow-based algorithm, seeks to minimize the mutual information $I_{\mathbbm{p}}(X;M)$.
GAIN \citep{GAIN}, an adversarial imputation method, did not mention targeting any of \eqref{eq:obsequivalence} directly, yet was later interpreted by \cite{LiuVelocity} as the dependency breaker that connects to $I_{\mathbbm{p}}(X;M)$. To the best of our knowledge, the last equivalence of the problems in \eqref{eq:problems} has not been noted before. 

We now show that MICE is precisely an algorithm solving the third line in that it increases the conditional entropy through each iteration.

\begin{restatable}{prop}{entropyincrease}[MICE as conditional entropy ascent algorithm]
\label{prop:entropyincrease}
Assume positivity (Assumption \ref{asm_positive_MDM}). Then for each $t$ and $j$,
\[
{\mathcal{H}_{\mathbbm{p}^t_j}(M\mid X)\ \ge\ \mathcal{H}_{\mathbbm{p}^t_{j-1}}(M\mid X)},
\]
with equality if and only if 
$\mathbbm{p}^t_j= \Phi_j \mathbbm{p}^t_{j-1} = \mathbbm{p}^t_{j-1}$. By $\Phi$ being the composite map, cross iterations it also holds that 
${\mathcal{H}_{\mathbbm{p}^t_j}(M\mid X)\ \ge\ \mathcal{H}_{\mathbbm{p}^{t-1}_{j}}(M\mid X)}$.
\end{restatable}

Hence, although the likelihood $L(p^t)$ of the imputed-data density $p^t(x):=\sum_m\mathbbm{p}^t(x,m)$ need not increase at every iteration, the conditional entropy $\mathcal{H}_{\mathbbm{p}^t}(M\mid X)$ never decreases. This does not yet show convergence of $(\mathbbm{p}^t)_{t\ge0}$. But if the sequence converges to some $\mathbbm{p}_\star$, because $\Phi$ is continuous (Lemma~\ref{lem:continuity}), the limit must be fixed point of $\Phi$ as 
$\mathrm{TV}\bigl(\Phi\mathbbm{p}_\star,\,\mathbbm{p}_\star\bigr)
\le
\mathrm{TV}\bigl(\Phi\mathbbm{p}_\star,\,\Phi\mathbbm{p}^t\bigr)
+\mathrm{TV}\bigl(\mathbbm{p}^{t+1},\,\mathbbm{p}_\star\bigr)$.
It is then natural to study the set of fixed points $\{\mathbbm{p}_\star \in \mathcal{S} \;: \Phi \mathbbm{p}_\star = \mathbbm{p}_\star\}$. 

\subsection{Convergence of Population-level MICE}

Returning to the problem $\max L(p)$, which we have shown MICE targets by Proposition~\ref{prop:equivalence}. Part (ii) of Theorem 5.2 in \cite{MLE} showed that it has a solution $p$ if and only if there exists some $p$ such that 
\begin{align}\label{eq:psidef}
    \Psi_p(x) = \sum_m \frac{\mathbbm{p}_0(x^{m}, m)}{p^{(m)}(x^{(m)})} = 1, \quad \mu \text{-a.e.}
\end{align}
The condition has an intuitive equivalent interpretation in that it is true if and only if $p$ admits an MAR representation of the observed density $\mathbbm{p}_0(x^{(m)}, m)$ (Proposition 5.3, \cite{MLE}), which means that there can be a MAR model that fits the observed data exactly, despite the truth missing mechanism being possibly MNAR.

We adopt the same formalization of MAR representation as \cite{MLE}:
\begin{dfn}[MAR Representation]\label{def:marrep}
    A density $p \in \densityspacemodel$ \emph{admits a MAR representation of} $\mathbbm{p}_0\bigl(x^{(m)}, m\bigr)$ if there exists a collection $\nu = (\nu_m)_{m \in \mathcal{M}}$ of measurable functions
    $\nu_m : \mathcal{X}^{(m)} \to [0,1]$ 
    with $\sum_{m} \nu_m\bigl(x^{(m)}\bigr) $ $= 1$ for
    a.e.\ $x$, such that
    \[
      \nu_m\bigl(x^{(m)}\bigr)\, p^{(m)}\bigl(x^{(m)}\bigr) = \mathbbm{p}_0\bigl(x^{(m)}, m\bigr)
    \]
    for every $m$ and Lebesgue-a.e.\ $x^{(m)}$. In such cases, we call the pair $(p, \nu)$ a MAR representation.
\end{dfn}

It is therefore natural to wonder if fixed points of $\Phi$ connects to MAR representation. This is true indeed, and notably, the two sets are exactly the same, as shown in (i) below:

\begin{restatable}{thm}{fixed}[Convergence point characterization]\label{prop:fixed}
Assume positivity (Assumption \ref{asm_positive_MDM}) and $\mathbb{P}(M=\mathbbm{1})=0$. For a MAR representation $(p,\nu)$ of $\mathbbm{p}_0$ (Definition~\ref{def:marrep}), let $\mathbbm{p}_{p,\nu}(x,m):=p(x)\,\nu_m(x^{(m)})$ be the joint density it induces on $\mathcal{X}\times\{0,1\}^d$.
Then 
\begin{enumerate}
    \item[(i)] $\Phi$ has a fixed point if and only if some $p\in\mathcal{D}$ admits a MAR representation of $\mathbbm{p}_0$ as
    \[
    \bigl\{\mathbbm{p}_\star \in\mathcal{S}:\ \Phi\mathbbm{p}_\star=\mathbbm{p}_\star\bigr\}
    =\bigl\{\mathbbm{p}_{p,\nu}:\ (p,\nu)\ \text{is a MAR representation of}\ \mathbbm{p}_0\bigr\}.
    \]
    Further, up to null sets, there is at most one fixed point $\mathbbm{p}$, whose completed-data density $p_{\star}(x)=\sum_m\mathbbm{p}_\star(x,m)$, is the solution to $  \arg\max_{p} L(p)$.
    \item[(ii)] If in addition Assumption \ref{def_MARlike} (MAR-like) holds, i.e.\ $W(x)=\sum_m\mathbb{P}(M=m\mid x^{(m)})=1$ for $\mu$-a.e.\ $x$, then MICE has an a.e. unique fixed point, $\mathbbm{p}(x,m)=p_0(x)\,\mathbb{P}(M=m\mid x^{(m)})$. Consequently, for every $\mathbbm{p}\in\mathcal{S}$,
    \[
        \Phi\mathbbm{p}=\mathbbm{p}
        \;\implies\;
        \sum_m\mathbbm{p}(x,m)=p_0(x)\quad\mu\text{-a.e.}
    \]
    \end{enumerate}
\end{restatable}

So \emph{if} MICE converges, its limit is the maximum likelihood solution, whatever the initialization and the order in which the variables are visited. Part (ii) says that under MAR-like which is weaker than MAR, the limit connects directly to the truth. We note that in (ii) $\mathbbm{p}(x,m) \neq \mathbbm{p}_0(x,m)$ in general, that is the joint distribution might be misspecified. Nonetheless, the marginal distribution of $X$ will be $p_0$, and obtaining the imputed dataset that can be seen as a draw from $p_0$ means simply taking the imputed datasets after MICE converges. There is no need to marginalize additionally, as the imputed dataset already contains each missingness pattern in its correct proportion.

It remains to remove the ``if'' part. 
This is done through a metric space convergence argument, using our formalization that sees MICE as generating a sequence $(\mathbbm{p}^t)_{t\ge0}$ in a complete metric space $(\mathcal{S},\mathrm{TV})$ (proved in Lemma~\ref{lem:complete_space}). 

\begin{restatable}{thm}{main}[Convergence of population MICE]\label{thm:main}
    Assume positivity (Assumption~\ref{asm_positive_MDM}) and $\mathbb{P}(M=\mathbbm{1})=0$. 
    If the sequence from MICE $(\mathbbm{p}^t)_{t\ge0}$ starting at $\mathbbm{p}^{t=0} \in\mathcal{S}$ is precompact (discussed in the following Proposition~\ref{prop:precompact}), 
    then $\Phi$ has a fixed point $\mathbbm{p}_\star$ and
    \[
    \lim_{t\to\infty}\mathrm{TV}\bigl(\mathbbm{p}^t,\; \mathbbm{p}_\star\bigr)=0.
    \]
\end{restatable}

Importantly, $\mathrm{TV}\bigl(\mathbbm{p}^t,\; \mathbbm{p}_\star\bigr) \to 0$ itself needs no assumption on the type of missingness. Even the existence of the fixed point $\mathbbm{p}_\star$ need not be additionally assumed. The existence arises from precompactness and the important finding that the conditional entropy is a non-decreasing, bounded function of MICE iterates (Proposition ~\ref{prop:entropyincrease}). Further, since $\mathcal{S}$ is complete, the limit point MICE converges to must stay a valid density. The type of missingness, nonetheless, needs to be assumed to determine how to interpret the limit. In particular, the marginal density $p_{\star}$ of the limit is always the maximum likelihood solution, but it gives the true density $p_0$ if the missingness is MAR-like.

However, precompactness is a rather abstract condition on the entire sequence $(\mathbbm{p}^t)_{t\ge0}$ and is hard to verify or interpret directly. Since the transition kernels generate this sequence, it is much more natural to impose conditions on them instead. Proposition~\ref{prop:precompact} gives one of the possible sets of sufficient conditions.

\begin{restatable}{prop}{precompact}\label{prop:precompact}
    Let each $(\mathcal{X}_j,\rho_j)$ be a compact metric space, and let $\rho(x,x')=\max_j\rho_j(x_j,x'_j)$. Suppose that for all $j$ and $t\ge1$ the kernel $\mathbbm{p}^t_{j-1}(x_j\mid x_{-j},M_j=0)$ satisfy the following conditions, where $B$, $\omega$ and $h_j$ do not depend on $t$.
    \begin{enumerate}
    \item[(C1)] \emph{Boundedness:} 
    There exists $B < \infty$ and $h_j \ge 0$ measurable with $\int h_j\,d\mu_j>0$ such that
    \[
    h_j(x_j)\le \mathbbm{p}^t_{j-1}(x_j\mid x_{-j},M_j=0)\le B
    \quad \text{ for all $x$ }.
    \] 
    \item[(C2)] \emph{Equicontinuity:} for all $x,x'$,
    \[
    \bigl|\mathbbm{p}^t_{j-1}(x_j\mid x_{-j},M_j=0)-\mathbbm{p}^t_{j-1}(x'_j\mid x'_{-j},M_j=0)\bigr|\le\omega\bigl(\rho(x,x')\bigr),
    \]
    where $\omega(\rho)\to 0$ as $\rho(x,x') \to 0$.
    \end{enumerate}
    Then $(\mathbbm{p}^t)_{t\ge0}$ is precompact.
\end{restatable}

Both are reasonably mild conditions.
The upper bound in (C1) prevents the imputed values from concentrating on sets of small $\mu$-measure, and the lower bound makes the influence of early iterations fade. Condition (C2) requires that similar records receive similar imputation distributions. These are conditions are for the imputation kernel so that the iterates $\mathbbm{p}^t$ do not become increasingly rough as $t$ grows.

To summarize our results (see also Figure~\ref{fig:mice-limit}), under positivity and $\mathbb{P}(M=\mathbbm{1})=0$ our answer to population convergence of MICE is that:%

\begin{enumerate}
    \item If the MICE sequence is precompact, for instance under (C1) and (C2) in Proposition~\ref{prop:precompact}, then MICE converges, and the complete-data density of its limit, $p_{\star}$, is the maximum likelihood solution for $\max L(p)$, connecting the (nonparametric) ignoring MLE and MICE.
    \item The limit $p_{\star}$ admits a MAR representation for the observed-data density $\mathbbm{p}_0$. In particular, a MAR representation exists if and only if MICE has a fixed point. If the missingness mechanism is
    \begin{itemize}
            \item MAR-like, which includes MAR, then MICE converges and the density of the limit is guaranteed to be the true ${p}_0$.
            \item MNAR, \cite[Theorem 5.1]{MLE} shows that for some $C > 0$,
          \begin{equation}\label{eq:varbound}
  \He^2(p_0,p_\star)\ \le\ C\,\E_{P_0}[(W(X)-1)^2].
\end{equation}

    \end{itemize}

\end{enumerate}

\section{Simulation Study}\label{sec:Sim}

In this section we illustrate our results on a few selected examples. We will consider two versions of the ``MAR challenge'' \citep{näf2024goodimputationmarmissingness, practical, MLE}, one that is actually MAR, and one that was modified to be MNAR. For $d=2$ and a given $X \sim P_0$, we consider the patterns $(m_1,m_2, m_3)=((0,0), (0,1), (1,0))$ and:

{\small
\[
\begin{gathered}[t]
    \text{(MAR)} \\
    \begin{aligned}
        &\Prob(M=m_1\mid x)=(G(x_1)+G(x_2))/3, \\
        &\Prob(M=m_2\mid x)=(2-G(x_1))/3, \\
        &\Prob(M=m_3\mid x)=(1-G(x_2))/3,
    \end{aligned}
\end{gathered}
\qquad\qquad
\begin{gathered}[t]
    \text{(MNAR)} \\
    \begin{aligned}
        &\Prob(M=m_1\mid x)=(G(x_1)+G(x_2))/3, \\
        &\Prob(M=m_2\mid x)=(2-G(x_2))/3, \\
        &\Prob(M=m_3\mid x)=(1-G(x_1))/3,
    \end{aligned}
\end{gathered}
\]
\[
\begin{gathered}[t]
    \text{(MAR-like MNAR)} \\
    \begin{aligned}
     &\Prob(M=m_1\mid x) = 1/2 \nonumber \\
     &     \Prob(M=m_2\mid x) = 1/4 - 1/2(G(x_1) - 1/2)(G(x_2) - 1/2)\nonumber \\ 
     &\Prob(M=m_3\mid x) = 1/4 + 1/2(G(x_1) - 1/2)(G(x_2) - 1/2),
\label{eq_MARlikemissing}
    \end{aligned}
\end{gathered}
\]
}
with $G$ defined depending on the example. Since the KL divergence is hard to estimate, we will compare the imputed distributions to an independent draw from the true $P_0$ (under MAR and MAR-like MNAR) and to an estimate of $P_{\star}$ (under MNAR) using the energy distance of \cite{EnergyDistance}. This is valid as, after convergence, the imputed datasets can be seen as draws from the marginal distribution of $X$ at the limit of MICE. Specifically, for $\tilde{X}_1, \ldots, \tilde{X}_n$ the imputed sample and $Y_1, \ldots, Y_n$ an independent random draw from either the true $P_0$ or an estimator of $P_{\star}$, we calculate the energy distance as:
\begin{align*}
  \widehat{D}^2
  = \frac{2}{n^2}\sum_{i=1}^{n}\sum_{j=1}^{n}\lVert \tilde{X}_i-Y_j\rVert
  - \frac{1}{n^2}\sum_{i=1}^{n}\sum_{i'=1}^{n}\lVert \tilde{X}_i-\tilde{X}_{i'}\rVert
  - \frac{1}{n^2}\sum_{j=1}^{n}\sum_{j'=1}^{n}\lVert Y_j-Y_{j'}\rVert.
\end{align*}

\cite{näf2024goodimputationmarmissingness} propose a MICE version that uses Distributional Random Forest (DRF) of \cite{DRF-paper} in each step, a method that is designed for the estimation of conditional distributions. In fact, any distributional estimator from which sampling is possible, such as \cite{shen2023engression}, can be used in each iteration step. However, in this section, we will focus on an older method, namely \texttt{mice$\_$rf} of \cite{CARTpaper0, CARTpaper1}. This method uses a standard random forest of \cite{breiman2001random}, but instead of predicting from it, draws random samples from the corresponding leaves, approximating a draw from the conditional distribution. Although simple, this approach has shown strong empirical performance.

The results in this section illustrate our theory on very simple two-dimensional examples with relatively complex missingness mechanisms. It also illustrates that, at least in these examples, convergence usually occurs in a few steps. While this might be due to the low-dimensions, Section \ref{app_additionalresults} in the supplementary material shows that the same holds true for $d=30$.

\subsection{MICE under MAR-like}\label{sec_simMAR}

We first consider the MAR setting and the original uniform copula example of \cite{näf2024goodimputationmarmissingness}. That is we take $d=2$, $\mathcal{X}=[0,1]^2$ and $p_0$ as, $p_0(x_1,x_2)=1 + (2x_1 - 1)(2x_2 - 1) $, with $G(x)=\max(x, 0.02)$. As an example of MAR-like MNAR, we instead consider $p_0$ to be independently uniform on $\mathcal{X}=[0,1]^2$ and $G(x)=x$.

\begin{figure}
    \centering
    \includegraphics[width=1\linewidth]{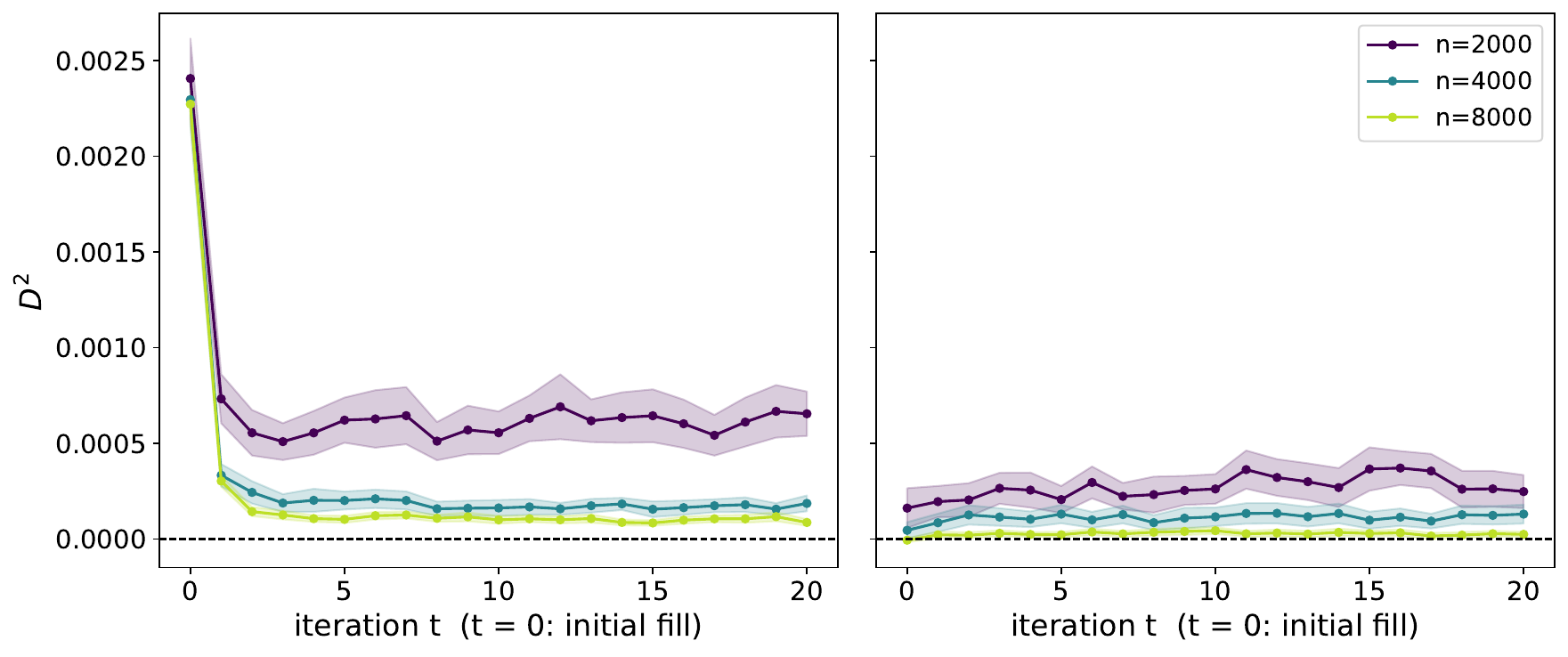}
    \caption{Relative energy distance of the \texttt{mice$\_$rf} imputation under MAR (Left) and MAR-like MNAR (Right).}
    \label{fig:MAR}
\end{figure}

Figure \ref{fig:MAR} shows the result for these two settings. The left plot shows quick convergence over iterations under MAR with the resulting distribution seemingly consistent, though  with a rather slow rate. The right plot shows the MAR-like MNAR example. Interestingly, here the initial distribution in \eqref{eq:initial} is already optimal. This is due to the simplicity of the example, as 
\[
\mathbbm{p}_0(x_1 \mid M_1=0)=p_0(x_1)\frac{\Prob(M_1=0\mid x_1)}{\Prob(M_1=0)}=p_0(x_1),
\]
and similarly with $X_2$. Since, $X_1$ and $X_2$ are independent, this shows that $\mathbbm{p}_0=\mathbbm{p}^{t=0}$. Nonetheless, following our theory and despite the finite sample bias, MICE essentially stays at this stationary point. This seems rather remarkable, as the random forest induces some spurious dependence between the two variables.



\subsection{MICE under MNAR}\label{sec_simMNAR}

Here, we take $G(x)=\max(\Phi(x), 0.02)$ and focus on the MNAR example. Contrary to before, we take $\mathcal{X}=\R^2$ and $P_0$ to be a mixture of Gaussians with $N=5$ components and randomly generated parameters. While this choice violates compactness of $\mathcal{X}$, it allows us to compare MICE to the regularized ``ignoring GMM'' estimator of \cite{MLE}. In this setting, and assuming a MAR representation $p_{\star}$ indeed exists, this estimator will have near $\sqrt{n}$- convergence to $p_{\star}$ and is thus a sensible comparison in lieu of the unavailable true $p_{\star}$.

\begin{figure}
    \centering
    \includegraphics[width=1\linewidth]{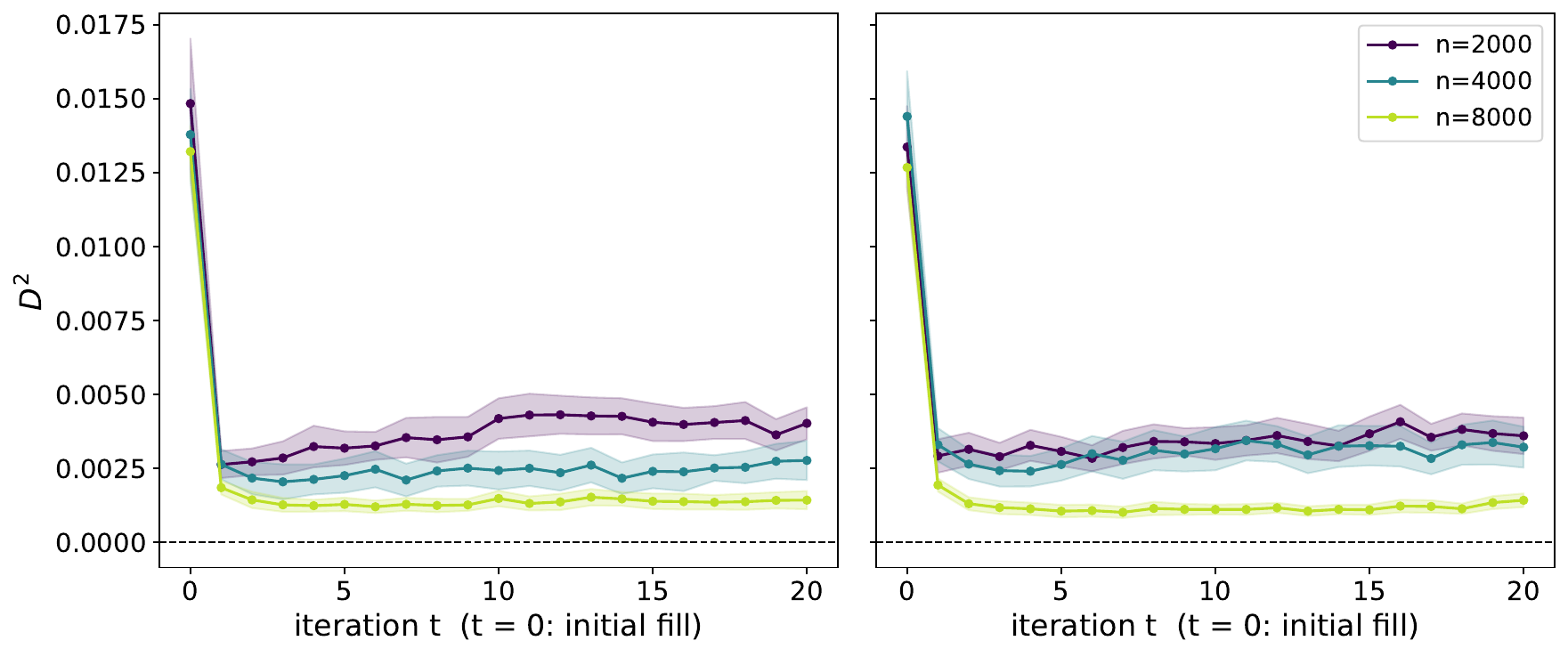}
    \caption{Relative energy distance of the \texttt{mice$\_$rf} imputation under MAR to the true distribution (Left) and to the estimated MNAR representation (Right).}
    \label{fig:MNAR}
\end{figure}

The right plot of Figure \ref{fig:MNAR} shows the results, where the MAR case on the left is simply added as a reference. While the estimation problem appears more difficult than before, likely because the random forest struggles with the Gaussian mixture structure, a fast convergence over iterations and constant decrease of the energy distance with increasing $n$ is again visible.
For completeness, Section \ref{app_additionalresults} studies the same setting for $d=30$, showing a similar pattern.

\section{Discussion}\label{seq:Discussion}

In this work, we establish for the first time a population-level convergence results for nonparametric MICE, an open problem for many years despite the wide use of MICE in practice. Figure~\ref{fig:mice-limit} summarizes our results. Several interesting implications follow: 

(1) Propositions~\ref{prop:equivalence} and~\ref{prop:entropyincrease} place MICE, EM and recent generative and deep learning methods for missing data under the same ignoring maximum likelihood problem. These methods were previously motivated and studied largely separately. This also illustrates the usefulness of the solution characterization provided by \cite{MLE}.
(2) MICE specifies neither a joint model for $X$ nor an explicit likelihood objective $L(p)$. Yet it still maximizes $L(p)$. To the best of our knowledge, this has not been established before for nonparametric MICE.
(3) Because these methods share a target, they can in principle be combined. This has already been done before, for example, the output of (parametric) MICE was used as a starting point in FLOWGEM of \citep{FLOWGEM}. However, this was treated as an ad hoc solution to the problem of finding an initial sample. Our analysis suggests that taking a nonparametric MICE approach as a starting point indeed makes sense and that MICE might be able to reach a neighborhood of the optimum rather quickly. We leave a comprehensive empirical study of such combinations to future work.
(4) Distributional metrics such as the energy distance could be a sensible way to check for the convergence of MICE. In particular, the energy distance between different iterations might be used as a stopping criterion. (5) Per Theorem~\ref{prop:fixed} and Theorem~\ref{thm:main}, although it was commonly assumed that MICE ``works'' under MAR, MICE is valid for a larger class of missingness, namely MAR-like (MNAR).

Finally, studying the asymptotic and finite sample behavior with actual estimators would be a natural and important next step.

\section{Statement on AI Use}\label{sec:AI}
Code provided by Claude AI was used for the simulation section in Python and to create Figure \ref{fig:mice-limit}. In addition, Claude AI was used cautiously to collect information and better understand the source material. For example, for Lemma \ref{lem:kernelcompact} in the supplementary material, discussion with Claude AI helped identify conditions on the kernel to make the overall sequence precompact. 

\newpage

\bibliographystyle{unsrt}
\bibliography{sample}

\newpage

\section{Supplementary Material}

In this supplementary material we provide additional simulation results in Section \ref{app_additionalresults} and the proofs of the main text in \ref{app_additionalresults}.

\subsection{Additonal Simulation Results}\label{app_additionalresults}

We extend the results in Section \ref{sec_simMNAR} in the main text to $d=30$, by simulating from a Gaussian mixture with $N=5$ components and randomly generated parameters for this $d$. The missingness mechanism is generated by randomly generating five missingness patterns and then using them in the \textsf{R} function ``ampute'' from the mice package \cite{ampute, mice}, with the options ``MAR'' and ``MNAR'' respectively. 

\begin{figure}
    \centering
    \includegraphics[width=1\linewidth]{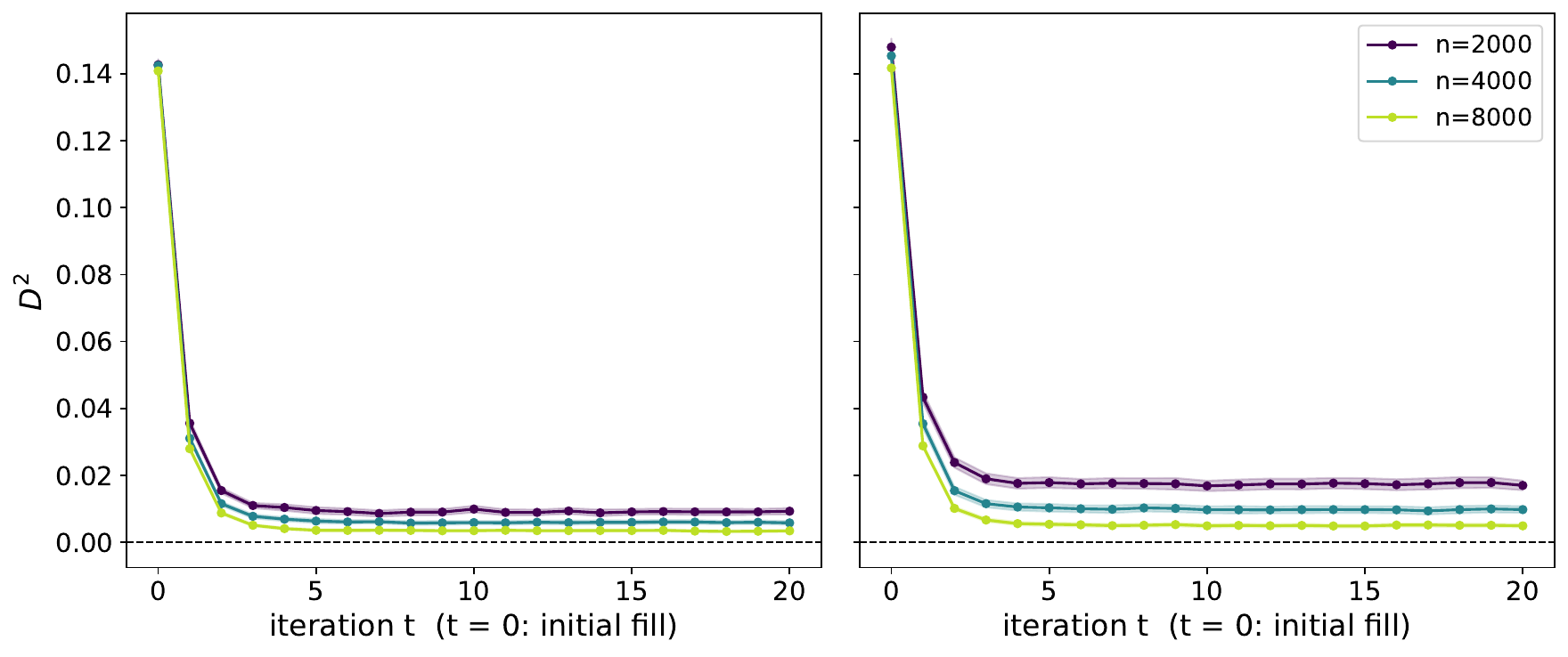}
    \caption{Relative energy distance of the \texttt{mice$\_$rf} imputation under MAR to the true distribution (Left) and to the estimated MNAR representation (Right).}
    \label{fig:MNARd30}
\end{figure}

Figure \ref{fig:MNARd30} shows the result, with a similar pattern as before: Convergence over iterations is quick, although now it appears to require around five iterations, whereas for $d=2$, three was arguably enough.

\subsection{Proofs}\label{app_proofs}

\equivalence*

\begin{proof}
We first mention a fact that we will repeatedly invoke. That is, for any $\mathbbm{p} \in \mathcal{S}$, $\mathbbm{p}(x^{(m), m}) = \mathbbm{p}_0(x^{(m)}, m)$. Hence for any function $f(x^{(m)},m)$,
\begin{equation}\label{eq:obsequivalence}
    \E_{\mathbbm{p}}[f(X^{(M)}, M)] = \E_{\mathbbm{p}_0}[f(X^{(M)}, M)].
\end{equation}

We now prove the equivalence using definition and \eqref{eq:obsequivalence}.
The first line holds by:
    \begin{align*}
    \mathbb{E}\Big[\mathrm{KL}\big(\mathbb{p}_{X\mid M}^{(M)}\,\|\,P^{(M)}\big)\Big]
    &= \mathbb{E}_{\mathbb{p}_0}\bigg[\log\frac{\mathbbm{p}_0(X^{(M)}\mid M)}{p_0^{(M)}(X^{(M)})}\bigg]
     + \mathbb{E}_{\mathbb{p}_0}\bigg[\log\frac{p_0^{(M)}(X^{(M)})}{p^{(M)}(X^{(M)})}\bigg]\\
    &= \mathbb{E}\Big[\mathrm{KL}\big(\mathbb{P}_{X\mid M}^{(M)}\,\|\,P_0^{(M)}\big)\Big] + \widetilde{\mathrm{KL}}(P_0\,\|\,P).
    \end{align*}

    The second line holds by:
    \begin{align*}
    \mathbb{E}\Bigl[\operatorname{KL}\bigl(\mathbb{P}^{(M)}_{X\mid M}\,\big\|\,P^{(M)}\bigr)\Bigr]
    &=\mathbb{E}_{\mathbbm{p}_0}\Bigl[\log\frac{\mathbbm{p}_0(X^{(M)}\mid M)}{p^{(M)}(X^{(M)})}\Bigr]\\
    &=\mathbb{E}_{\mathbbm{p}_0}\bigl[\log\mathbbm{p}_0(X^{(M)}\mid M)\bigr]-\mathbb{E}_{\mathbbm{p}_0}\bigl[\log p^{(M)}(X^{(M)})\bigr]\\
    &=-\mathcal{H}_{\mathbbm{p}_0}(X^{(M)}\mid M)-L(p).
    \end{align*}
    
    The third line holds as:
    \begin{align*}
    L(p)
    &=\mathbb{E}_{\mathbbm{p}}\bigl[\log p^{(M)}(X^{(M)})\bigr]
    =\mathbb{E}_{\mathbbm{p}}\Bigl[\log\frac{p(X)}{p(X^{(\bar M)}\mid X^{(M)})}\Bigr]\\
    &=\mathbb{E}_{\mathbbm{p}}\Bigl[\log\frac{p(X)}{\mathbbm{p}(X^{(\bar M)}\mid X^{(M)},M)}\Bigr]
    +\mathbb{E}_{\mathbbm{p}}\Bigl[\log\frac{\mathbbm{p}(X^{(\bar M)}\mid X^{(M)},M)}{p(X^{(\bar M)}\mid X^{(M)})}\Bigr]\\
    &=\operatorname{ELBO}(\mathbbm{p},p)
    +\mathbb{E}_{\mathbbm{p}_0}\Bigl[\operatorname{KL}\bigl(\mathbbm{p}(\cdot\mid X^{(M)},M)\,\big\|\,p(\cdot\mid X^{(M)})\bigr)\Bigr]\\
    &\ge\operatorname{ELBO}(\mathbbm{p},p).
    \end{align*}
    as $\operatorname{KL} \ge 0$ for any two densities. The first and last equality uses \eqref{eq:obsequivalence}.

    For the forth line:
    Note that by definition and \eqref{eq:obsequivalence},
    \begin{align}\label{eq:firststep}
        -\mathcal{H}_{\mathbbm{p}_0}(X^{(M)}\mid M)-\operatorname{ELBO}(\mathbbm{p},p)
        &{=}\mathbb{E}_{\mathbbm{p}}\Bigl[\log\frac{\mathbbm{p}_0(X^{(M)}\mid M)\,\mathbbm{p}(X^{(\bar M)}\mid X^{(M)},M)}{p(X)}\Bigr].
    \end{align}
    By the same reasoning as \eqref{eq:obsequivalence}, for any $\mathbbm{p} \in \mathcal{S}$,
    \[
    \mathbbm{p}(x \mid m) 
    = \mathbbm{p}(x^{(m)} \mid m) \mathbbm{p}(x^{(\bar{m})} \mid x^{(m)}, m)
    = \mathbbm{p}_0(x^{(m)} \mid m) \mathbbm{p}(x^{(\bar{m})} \mid x^{(m)}, m).
    \]
    Plugging back into \eqref{eq:firststep} gives
    \begin{align*}
    -\mathcal{H}_{\mathbbm{p}_0}(X^{(M)}\mid M)-\operatorname{ELBO}(\mathbbm{p},p)
    &{=}\mathbb{E}_{\mathbbm{p}}\Bigl[\log\frac{\mathbbm{p}(X\mid M)}{p(X)}\Bigr]\\
    &{=}\mathbb{E}_{\mathbbm{p}}\Bigl[\log\frac{\mathbbm{p}(X\mid M)}{\mathbbm{p}(X)}\Bigr]
    +\mathbb{E}_{\mathbbm{p}}\Bigl[\log\frac{\mathbbm{p}(X)}{p(X)}\Bigr]\\
    &{=}\mathcal{H}_{\mathbbm{p}_0}(M)-\mathcal{H}_{\mathbbm{p}}(M\mid X)
    +\mathrm{KL}\bigl(\mathbbm{p}(x)\,\big\|\,p(x)\bigr).
    \end{align*}
    To maximize the left hand side with respect to $\mathbbm{p}$ and $p$: 
    fix $\mathbbm{p}$ first and maximize over $p$ on both sides, then $\mathrm{KL}$ is minimized at $p = \mathbbm{p}$, attaining a value of zero. Then maximizing over $\mathbbm{p}$ gives the desired equation.

    Finally the last equality holds as:
    \begin{align*}
    I_{\mathbbm{p}}(X;M)
    &=\mathbb{E}_{\mathbbm{p}}\bigl[\log\mathbbm{p}(M\mid X)\bigr]-\mathbb{E}_{\mathbbm{p}}\bigl[\log\mathbbm{p}(M)\bigr]\\
    &=\mathcal{H}_{\mathbbm{p}}(M)-\mathcal{H}_{\mathbbm{p}}(M\mid X)\\
    &=\mathcal{H}_{\mathbbm{p}_0}(M)-\mathcal{H}_{\mathbbm{p}}(M\mid X),
    \end{align*}
    where the last equality uses $\mathbbm{p}(m)=\mathbbm{p}_0(m)$ again by \eqref{eq:obsequivalence}.
\end{proof}

\medskip

\entropyincrease*

\begin{proof}
For simplicity, for any fixed $t,j$, denote 
$\mathbbm{p} = \mathbbm{p}^t_{j-1}$, 
$\mathbbm{p}' = \mathbbm{p}^t_{j}$, the one-coordinate forward completion. Moreover, define
\begin{align*}
    I_{\mathbbm{p}}(M;X_j\mid X_{-j})=\mathbb{E}_{\mathbbm{p}}\Bigl[\log\frac{\mathbbm{p}(X_j\mid X_{-j},M)}{\mathbbm{p}(X_j\mid X_{-j})}\Bigr].
\end{align*}
With this definition, for any $\mathbbm{p} \in \mathcal{S}$,
\begin{align*}
    \mathcal{H}_{\mathbbm{p}}(M\mid X_{-j})-I_{\mathbbm{p}}(M;X_j\mid X_{-j})
    &{=}-\mathbb{E}_{\mathbbm{p}}\bigl[\log\mathbbm{p}(M\mid X_{-j})\bigr]
     -\mathbb{E}_{\mathbbm{p}}\Bigl[\log\frac{\mathbbm{p}(X_j\mid X_{-j},M)}{\mathbbm{p}(X_j\mid X_{-j})}\Bigr]\\
    &{=}-\mathbb{E}_{\mathbbm{p}}\Bigl[\log\frac{\mathbbm{p}(M\mid X_{-j})\,\mathbbm{p}(X_j\mid X_{-j},M)}{\mathbbm{p}(X_j\mid X_{-j})}\Bigr]\\
    &{=}-\mathbb{E}_{\mathbbm{p}}\Bigl[\log\frac{\mathbbm{p}(X_j,M\mid X_{-j})}{\mathbbm{p}(X_j\mid X_{-j})}\Bigr]\\
    &{=}-\mathbb{E}_{\mathbbm{p}}\bigl[\log\mathbbm{p}(M\mid X)\bigr] 
    \,\,{=}\,\,\mathcal{H}_{\mathbbm{p}}(M\mid X).
\end{align*}
Hence 
\begin{align}\label{proof:H_step1}
    &\quad \mathcal{H}_{\mathbbm{p}'}(M\mid X)-\mathcal{H}_{\mathbbm{p}}(M\mid X) \nonumber\\
    &{=}\bigl[\mathcal{H}_{\mathbbm{p}'}(M\mid X_{-j})-I_{\mathbbm{p}'}(M;X_j\mid X_{-j})\bigr] - \bigl[\mathcal{H}_{\mathbbm{p}}(M\mid X_{-j})-I_{\mathbbm{p}}(M;X_j\mid X_{-j})\bigr] \nonumber\\
    &{=}I_{\mathbbm{p}}(M;X_j\mid X_{-j})-I_{\mathbbm{p}'}(M;X_j\mid X_{-j}) \nonumber\\
    &{=}\mathbb{E}_{\mathbbm{p}}\Bigl[\log\frac{\mathbbm{p}(X_j\mid X_{-j},M)}{\mathbbm{p}(X_j\mid X_{-j})}\Bigr]-\mathbb{E}_{\mathbbm{p}'}\Bigl[\log\frac{\mathbbm{p}'(X_j\mid X_{-j},M)}{\mathbbm{p}'(X_j\mid X_{-j})}\Bigr],
\end{align}
where the second equality holds as $\mathbbm{p}'(x_{-j}, m) = \mathbbm{p}(x_{-j}, m)$ by definition of $\Phi_j$ (that $\Phi_j$ does not touch coordinates other than $j$) implies $\mathcal{H}_{\mathbbm{p}'}(M \mid X_{-j}) = \mathcal{H}_{\mathbbm{p}}(M \mid X_{-j})$.
For the second term in \eqref{proof:H_step1}, substitute $\mathbbm{p}'(X_j \mid X_{-j}, M)$ as a function of $\mathbbm{p}$ based on the definition of $\Phi_j$ \eqref{def:Phi}, and using 
$\mathbbm{p}'(X_j \mid X_{-j}) = \mathbbm{p}(X_j \mid X_{-j}, M = 0)$ gives
\begin{align*}
&\quad \mathbb{E}_{\mathbbm{p}'}\Bigl[\log\frac{\mathbbm{p}'(X_j\mid X_{-j},M)}{\mathbbm{p}'(X_j\mid X_{-j})}\Bigr] \\
&=\mathbb{E}_{\mathbbm{p}'}\Bigl[\mathbbm{1}\{M_j=1\}\log\frac{\mathbbm{p}(X_j\mid X_{-j},M_j=0)}{\mathbbm{p}(X_j\mid X_{-j},M_j=0)}\Bigr]
\;+\; \mathbb{E}_{\mathbbm{p}'}\Bigl[\mathbbm{1}\{M_j=0\}\log\frac{\mathbbm{p}(X_j\mid X_{-j},M)}{\mathbbm{p}(X_j\mid X_{-j},M_j=0)}\Bigr]\\
&=\mathbb{E}_{\mathbbm{p}}\Bigl[\mathbbm{1}\{M_j=0\}\log\frac{\mathbbm{p}(X_j\mid X_{-j},M)}{\mathbbm{p}(X_j\mid X_{-j},M_j=0)}\Bigr],
\end{align*}
where in the last step we used the fact that $\mathbbm{p}'(x,m)=\mathbbm{p}(x,m)$ for $m$ such that $m_j=0$.

Plugging it back to \eqref{proof:H_step1} gives
\begin{align*}
    &\quad \mathcal{H}_{\mathbbm{p}'}(M\mid X)-\mathcal{H}_{\mathbbm{p}}(M\mid X)\\
    &{=}\mathbb{E}_{\mathbbm{p}}\Bigl[\log\frac{\mathbbm{p}(X_j\mid X_{-j},M)}{\mathbbm{p}(X_j\mid X_{-j})}\Bigr] 
    -
    \mathbb{E}_{\mathbbm{p}}\Bigl[\mathbbm{1}\{M_j=0\}\log\frac{\mathbbm{p}(X_j\mid X_{-j},M)}{\mathbbm{p}(X_j\mid X_{-j},M_j=0)}\Bigr]\\
    &{=}\mathbb{E}_{\mathbbm{p}}\Bigl[\mathbbm{1}\{M_j=0\}\log\frac{\mathbbm{p}(X_j\mid X_{-j},M)}{\mathbbm{p}(X_j\mid X_{-j})}\Bigr] 
    + 
    \mathbb{E}_{\mathbbm{p}}\Bigl[\mathbbm{1}\{M_j=1\}\log\frac{\mathbbm{p}(X_j\mid X_{-j},M)}{\mathbbm{p}(X_j\mid X_{-j})}\Bigr]\\
    &\quad -
    \mathbb{E}_{\mathbbm{p}}\Bigl[\mathbbm{1}\{M_j=0\}\log\frac{\mathbbm{p}(X_j\mid X_{-j},M)}{\mathbbm{p}(X_j\mid X_{-j},M_j=0)}\Bigr]\\
    &{=} \mathbb{E}_{\mathbbm{p}}\Bigl[\mathbbm{1}\{M_j=1\}\log\frac{\mathbbm{p}(X_j\mid X_{-j},M)}{\mathbbm{p}(X_j\mid X_{-j})}\Bigr]
    +\mathbb{E}_{\mathbbm{p}}\Bigl[\mathbbm{1}\{M_j=0\}\log\frac{\mathbbm{p}(X_j\mid X_{-j},M_j=0)}{\mathbbm{p}(X_j\mid X_{-j})}\Bigr]\\
    &{=} \mathbb{E}_{\mathbbm{p}}\Bigl[\mathbbm{1}\{M_j=1\}\,\mathbb{E}_{\mathbbm{p}}\Bigl[\log\frac{\mathbbm{p}(X_j\mid X_{-j},M)}{\mathbbm{p}(X_j\mid X_{-j})}\Bigm| X_{-j},M\Bigr]\Bigr] \\
    &\quad + \mathbb{E}_{\mathbbm{p}}\Bigl[\mathbbm{p}(M_j=0\mid X_{-j})\,\mathbb{E}_{\mathbbm{p}}\bigl[\log\frac{\mathbbm{p}(X_j\mid X_{-j},M_j=0)}{\mathbbm{p}(X_j\mid X_{-j})}\bigm| X_{-j},M_j=0\bigr]\Bigr]\\
    &{=} \mathbb{E}_{\mathbbm{p}}\Bigl[\mathbbm{1}\{M_j=1\}\operatorname{KL}\bigl(\mathbbm{p}(\cdot\mid X_{-j},M)\,\big\|\,\mathbbm{p}(\cdot\mid X_{-j})\bigr)\Bigr] \\
    &\quad + \mathbb{E}_{\mathbbm{p}}\Bigl[\mathbbm{p}(M_j=0\mid X_{-j})\operatorname{KL}\bigl(\mathbbm{p}(\cdot\mid X_{-j},M_j=0)\,\big\|\,\mathbbm{p}(\cdot\mid X_{-j})\bigr)\Bigr]\\
    & \geq 0,
\end{align*}
as $\mathrm{KL} \geq 0$ for any two densities.

Hence if $\mathcal{H}_{\mathbbm{p}'}(M\mid X)-\mathcal{H}_{\mathbbm{p}}(M\mid X) = 0$, it must be that for $\mu_{-j}$-a.e.\ $x_{-j}$,
\begin{equation}\label{eq:eqcase}
\begin{aligned}
\mathbbm{p}(\cdot\mid x_{-j},M_j=0)&=\mathbbm{p}(\cdot\mid x_{-j}), \qquad \text{and}\\
\mathbbm{p}(\cdot\mid x_{-j},m)&=\mathbbm{p}(\cdot\mid x_{-j}) \qquad\text{for each $m$ with $m_j=1$ and $\mathbbm{p}_{-j}(x_{-j},m)>0$}.
\end{aligned}
\end{equation} 
For $m_j = 1$, \eqref{eq:eqcase} gives
\begin{align*}
    \mathbbm{p}(x,m)=\mathbbm{p}(x_{-j},m)\,\mathbbm{p}(x_j\mid x_{-j},m)
    &{=}\mathbbm{p}(x_{-j},m)\,\mathbbm{p}(x_j\mid x_{-j}) \\
    &{=}\mathbbm{p}(x_{-j},m)\,\mathbbm{p}(x_j\mid x_{-j},M_j=0)
    \;{=}\;\mathbbm{p}'(x,m).
\end{align*}
Conversely, $\mathbbm{p}(x,m) = \mathbbm{p}'(x,m)$ implies $\mathcal{H}_{\mathbbm{p}'}(M\mid X)-\mathcal{H}_{\mathbbm{p}}(M\mid X) = 0$ from definition.

Finally, fix any $j$, for one more iteration, telescoping gives
\begin{align*}
&\quad \mathcal{H}_{\mathbbm{p}^t_j}(M\mid X)-\mathcal{H}_{\mathbbm{p}^{t-1}_j}(M\mid X)\\
&{=}\sum_{i=j+1}^{d}\Bigl[\mathcal{H}_{\mathbbm{p}^{t-1}_i}(M\mid X)-\mathcal{H}_{\mathbbm{p}^{t-1}_{i-1}}(M\mid X)\Bigr] \;+\;\sum_{i=1}^{j}\Bigl[\mathcal{H}_{\mathbbm{p}^{t}_i}(M\mid X)-\mathcal{H}_{\mathbbm{p}^{t}_{i-1}}(M\mid X)\Bigr]
\;{\ge}\;0,
\end{align*}
with the convention that $\mathcal{H}_{\mathbbm{p}^{t}_{0}}(M\mid X)=\mathcal{H}_{\mathbbm{p}^{t-1}_{d}}(M\mid X).$ 
\end{proof}

\medskip

\begin{lemma}\label{lem:Phicomp}
For any $\mathbbm{p}\in\mathcal{S}$, $\Phi$ has the property that 
\[
\Phi\mathbbm{p}=\mathbbm{p}\quad\Longleftrightarrow\quad\Phi_j\mathbbm{p}=\mathbbm{p}\ \text{ for every } j=1,\dots,d.
\]
\end{lemma}

\begin{proof}
    If $\Phi_j\mathbbm{p}=\mathbbm{p}\ \text{ for every } j=1,\dots,d$, 
    \[
    \Phi\mathbbm{p}
    =\Phi_d\circ\cdots\circ\Phi_2\circ\Phi_1\mathbbm{p}
    =\Phi_d\circ\cdots\circ\Phi_2\mathbbm{p}
    =\cdots
    =\Phi_d\mathbbm{p}
    =\mathbbm{p}.
    \]
    If $\Phi\mathbbm{p}=\mathbbm{p}$, then as each term in 
    $\sum_{i=1}^{j}\Bigl[\mathcal{H}_{\mathbbm{p}^{t}_i}(M\mid X)-\mathcal{H}_{\mathbbm{p}^{t}_{i-1}}(M\mid X)\Bigr]$ must be non-negative, every term must be $0$. Per the argument in the proof of Proposition~\eqref{prop:entropyincrease}, it must be $\mathbbm{p}^t_j = \mathbbm{p}^t_{j-1}$ for every $j$ and $t$. Hence
    $\Phi_j\mathbbm{p}=\mathbbm{p}\ \text{ for every } j=1,\dots,d$.
\end{proof}

\medskip

\fixed*

\begin{proof}
    (i)
    Suppose $\Phi\mathbbm{p}=\mathbbm{p}$. Let 
\begin{align}\label{pdef}
        p(x) := \sum_m \mathbbm{p}(x,m),
    \qquad
    \mathbbm{p}(M = m \mid X = x) := \frac{\mathbbm{p}(x, m)}{p(x)}.
\end{align}
    It remains to find $\nu_m(x^{(m)})$ satisfying 
    $\sum_m \nu_m(x^{(m)}) = 1$ and 
    $\nu_m(x^{(m)})p^{(m)}(x^{(m)}) = \mathbbm{p}(x^{(m)}, m)$.
    By Lemma~\ref{lem:Phicomp}, $\Phi_j\mathbbm{p}=\mathbbm{p}$ for every $j$.
    First we show that $\mu$-a.e., 
    \begin{align}
        \mathbbm{p}(M = m\mid X = x) = \mathbbm{p}(M = m \mid X_{-j} = x_{-j}) 
        \quad \text{ for every $j \in J_m := \{j\;:\; m_j = 1\}$},
    \end{align}
    where $J_m$ denotes the set of missing coordinates of $m$. 
    Indeed, if $\mathbbm{p}_{-j}(x_{-j},m)=0$, 
    $0=\mathbbm{p}_{-j}(x_{-j},m)=\int\mathbbm{p}(x,m)\,d\mu_j(x_j)$
    and $\mathbbm{p}(x,m)\ge 0$ implies 
    $\mathbbm{p}(x,m)=0\ \text{ for }\mu_j\text{-a.e.\ }x_j$.
    Thus,   
    $\mathbbm{p}(M = m\mid X = x) = 0=\mathbbm{p}(M = m \mid X_{-j} = x_{-j})$ a.e. If $\mathbbm{p}_{-j}(x_{-j},m)>0$,
    \begin{align*}
        &\quad \mathbbm{p}(M=m\mid X=x)\\
        &\;{=}\;\frac{\mathbbm{p}(x,m)}{p(x)}
        \;{=}\;\frac{\mathbbm{p}_{-j}(x_{-j},m)\,\mathbbm{p}(x_j\mid x_{-j},m)}{p_{-j}(x_{-j})\,\mathbbm{p}(x_j\mid x_{-j})}\\
        &\;{=}\;\frac{\mathbbm{p}_{-j}(x_{-j},m)\,\mathbbm{p}(x_j\mid x_{-j})}{p_{-j}(x_{-j})\,\mathbbm{p}(x_j\mid x_{-j})}
        \;{=}\;\frac{\mathbbm{p}_{-j}(x_{-j},m)}{p_{-j}(x_{-j})}
        \;{=}\;\mathbbm{p}(M=m\mid X_{-j}=x_{-j}),
    \end{align*}
    where the third equality uses \eqref{eq:eqcase}.

    For any $j\in J_m$, integrating above over $x_j$ leaves the equality intact:
    \begin{equation}\label{eq:intj}
    \begin{aligned}
        &\int\mathbbm{p}(M=m\mid X=x)\,d\mu_j(x_j)
        \;{=}\int\mathbbm{p}(M=m\mid X_{-j}=x_{-j})\,d\mu_j(x_j)\\
        {=}\;&\mathbbm{p}(M=m\mid X_{-j}=x_{-j})
        \;{=}\; \mathbbm{p}(M=m\mid X=x).
    \end{aligned}
    \end{equation}
    Defining $\nu_m(x^{(m)})$ through nested integrals over $J_m=\{j_1,\dots,j_k\}$ hence provides $\nu_m(x^{(m)})$ as a function of $X^{(m)}$: That is,
    \begin{align}\label{eq_nudef}
           \nu_m\bigl(x^{(m)}\bigr)
        &:=\int\mathbbm{p}(M=m\mid X=x)\,d\mu\bigl(x^{(\bar m)}\bigr)
    \end{align}
    has
    \begin{align*}
        \nu_m\bigl(x^{(m)}\bigr)
        &{=}\int\!\cdots\!\int\Bigl[\int\mathbbm{p}(M=m\mid X=x)\,d\mu_{j_k}(x_{j_k})\Bigr]\,d\mu_{j_{k-1}}(x_{j_{k-1}})\cdots d\mu_{j_1}(x_{j_1})\\
        &{=}\cdots
        {=}\int\mathbbm{p}(M=m\mid X=x)\,d\mu_{j_1}(x_{j_1})\\
        &{=}\mathbbm{p}(M=m\mid X=x)\qquad\mu\text{-a.e.}
    \end{align*}
    Thus, $(p,\nu)$, with $p$ as in \eqref{pdef} and $\nu = (\nu_m)_m$ as in \eqref{eq_nudef} is a MAR representation of $\mathbbm{p}_0$, since
    \begin{align*}
        \mathbbm{p}(x,m)&\;{=}\;p(x)\,\mathbbm{p}(M=m\mid X=x)\;{=}\;p(x)\,\nu_m\bigl(x^{(m)}\bigr),\\
        \sum_m\nu_m\bigl(x^{(m)}\bigr)&\;{=}\;\sum_m\mathbbm{p}(M=m\mid X=x)\;{=}\;\frac{\sum_m\mathbbm{p}(x,m)}{p(x)}\;{=}\;1, \quad \text{ and }\\
        \nu_m\bigl(x^{(m)}\bigr)\,p^{(m)}\bigl(x^{(m)}\bigr)
        &\;{=}\;\int\nu_m\bigl(x^{(m)}\bigr)\,p(x)\,d\mu\bigl(x^{(\bar m)}\bigr)
        \;{=}\;\int\mathbbm{p}(x,m)\,d\mu\bigl(x^{(\bar m)}\bigr)
        \;{=}\;\mathbbm{p}_0\bigl(x^{(m)},m\bigr).
    \end{align*}

    For the other direction, suppose $(p, \nu)$ is a MAR representation of $\mathbbm{p}_0$. 
    Let 
    \[
    \mathbbm{p}_{p,\nu}(x,m) := p(x)\nu_m(x^{(m)}).
    \]
Then $\mathbbm{p}_{p,\nu} \in \mathcal{S}$ holds as for any $m$, 
    \[
    \mathbbm{p}_{p,\nu}(x^{(m)},m) = \int \mathbbm{p}_{p,\nu}(x,m) d\mu(x^{(\bar{m})}) = p(x^{m})\nu_m(x^{(m)}) = \mathbbm{p}_0(x^{m}, m).
    \]

    Now we show $\Phi \mathbbm{p}_{p,\nu} = \mathbbm{p}_{p,\nu}$: 
    For any given $j$ and $\Phi_j \mathbbm{p}_{p,\nu}$, there are two cases. For $\{j : m_j = 0\}$, automatically $(\Phi_j \mathbbm{p}_{p,\nu})(x,m) = \mathbbm{p}_{p,\nu}(x,m)$ by \eqref{def:Phi}. 
    For $\{ j : m_j = 1\}$, $\mu$-a.e.,
    Since $\sum_m\nu_m=1$, the total weight of the patterns that observe $x_j$ is
    \[
    \sum_{m:\,m_j=0}\nu_m\bigl(x^{(m)}\bigr)=1-\sum_{m':\,m'_j=1}\nu_{m'}\bigl(x^{(m')}\bigr),
    \]
    which is a function of $x_{-j}$ only, as $x_j$ is not part of $x^{(m')}$ when $m'_j=1$. So $\mu$-a.e.,
    \begin{align*}
        \sum_{m:\,m_j=0}\mathbbm{p}_{p,\nu}(x,m)&{=}p(x)\sum_{m:\,m_j=0}\nu_m\bigl(x^{(m)}\bigr){=}p(x)\Bigl(1-\sum_{m':\,m'_j=1}\nu_{m'}\bigl(x^{(m')}\bigr)\Bigr),\\
        \sum_{m:\,m_j=0}\mathbbm{p}_{p,\nu, -j}(x_{-j},m)&{=}\int p(x)\Bigl(1-\sum_{m':\,m'_j=1}\nu_{m'}\bigl(x^{(m')}\bigr)\Bigr)\,d\mu_j(x_j)\\
        &{=}p_{-j}(x_{-j})\Bigl(1-\sum_{m':\,m'_j=1}\nu_{m'}\bigl(x^{(m')}\bigr)\Bigr)
        \ {\ge}\ \mathbbm{p}_{{p,\nu},-j}(x_{-j},0)\ {>}\ 0,
    \end{align*}
    and the transition kernel is
    \[
    \mathbbm{p}_{{p,\nu},j}\bigl(x_j\mid x_{-j},M_j=0\bigr)
    =\,\frac{p(x)\Bigl(1-\sum_{m':\,m'_j=1}\nu_{m'}\bigl(x^{(m')}\bigr)\Bigr)}{p_{-j}(x_{-j})\Bigl(1-\sum_{m':\,m'_j=1}\nu_{m'}\bigl(x^{(m')}\bigr)\Bigr)}
    =\,\frac{p(x)}{p_{-j}(x_{-j})}.
    \]
    Hence, with \eqref{def:Phi} the definition of $\Phi_j$,
    \begin{align*}
        &\quad (\Phi_j\mathbbm{p}_{p,\nu})(x,m) \\
        &\,{=}\,\frac{p(x)}{p_{-j}(x_{-j})}\int p(x)\,\nu_m\bigl(x^{(m)}\bigr)\,d\mu_j(x_j)
        \,{=}\,\frac{p(x)}{p_{-j}(x_{-j})}\,p_{-j}(x_{-j})\,\nu_m\bigl(x^{(m)}\bigr)\\
        &\,{=}\,p(x)\,\nu_m\bigl(x^{(m)}\bigr)
        \,{=}\,\mathbbm{p}_{p,\nu}(x,m).
    \end{align*}
    We've shown $\Phi_j \mathbbm{p}_{p,\nu} = \mathbbm{p}_{p,\nu}$ for every $j$, completing the proof for (i) by Lemma~\ref{lem:Phicomp}.\\

    (ii) We note that, by (iv) of Theorem~5.2 in \cite{MLE}, under MAR-like MNAR, $p_0$ is the solution for $\arg\max L(p)$, and $\Psi_{p_0}=1$ a.e. Thus, by  \cite[Proposition~5.3]{MLE} $p_0$ admits a MAR representation $(p_0,\nu)$ of $\mathbbm{p}_0$. By the previous result (i) of this proposition, 
    $\mathbbm{p}:=\mathbbm{p}_{p_0,\nu}$ is a fixed point of $\Phi$. Using Proposition~5.3 of \cite{MLE} again, with $p_0>0$ a.e., $\nu$ is determined by
    \[
    \nu_m\bigl(x^{(m)}\bigr)=\frac{\mathbbm{p}_0\bigl(x^{(m)},m\bigr)}{p_0^{(m)}\bigl(x^{(m)}\bigr)}=\mathbb{P}\bigl(M=m\mid x^{(m)}\bigr),
    \]
    hence
    \[
    \mathbbm{p}(x,m)=p_0(x)\,\nu_m\bigl(x^{(m)}\bigr)=p_0(x)\,\mathbb{P}\bigl(M=m\mid x^{(m)}\bigr).
    \]
    Combined with condition $W(x)=1$,
    \[
    \sum_m\mathbbm{p}(x,m)=p_0(x)\sum_m\mathbb{P}\bigl(M=m\mid x^{(m)}\bigr)=p_0(x)\,W(x)=p_0(x)\qquad\mu\text{-a.e.},
    \]
    and this holds for any $\mathbbm{p}\in\mathcal{S}$ with $\Phi\mathbbm{p}=\mathbbm{p}$.
\end{proof}

\begin{lemma}\label{lem:complete_space}
    $(\mathcal{S}, \mathrm{TV})$ is a complete metric space.
\end{lemma}

\begin{proof}
    It suffices to show that $\mathcal{S}$ is a closed subset of $L^1(\mu \otimes \#)$. Let $(\mathbbm{p}^t)_{t\ge0} \subset \mathcal{S}$ a sequence with $\mathrm{TV}(\mathbbm{p}^t, \; \mathbbm{p}) \to 0$, for $\mathbbm{p} \in L^1(\mu \otimes \#)$. For each $m$, 
    \[
    \int\Bigl|\mathbbm{p}_0(x^{(m)},m)-\int\mathbbm{p}(x,m)\,d\mu(x^{(\bar m)})\Bigr|\,d\mu(x^{(m)})
    \;\le\;\int\bigl|\mathbbm{p}^t(x,m)-\mathbbm{p}(x,m)\bigr|\,d\mu(x)\;\longrightarrow\;0,
    \]
    so $\mathbbm{p}(x^{(m)},m)=\mathbbm{p}_0(x^{(m)},m)$ $\mu$-a.e.
    $\mathbbm{p}$ is also a valid density on $(X,M)$: 
    $\mathbbm{p}\ge 0$ as $\mathbbm{p}^t\ge 0$ and a subsequence of $(\mathbbm{p}^t)_{t\ge0}$ converges to $\mathbbm{p}$ $\mu\otimes\#$-a.e.; also
    $\sum_m\int\mathbbm{p}(x,m)\,d\mu(x)=\sum_m\int\mathbbm{p}_0(x^{(m)},m)\,d\mu(x^{(m)})=1$.
    Hence $\mathbbm{p} \in \mathcal{S}$, and $\mathcal{S}$ is closed.
\end{proof}

\begin{lemma}\label{lem:continuity}
    Under positivity (Assumption \ref{asm_positive_MDM}), $\Phi_j$, $\Phi$ and $\mathcal{H}$ are continuous on $(\mathcal{S},\mathrm{TV})$.
\end{lemma}

\begin{proof}
    \medskip\noindent\textbf{$\mathbf{\Phi_j}$ and $\mathbf{\Phi}$ are continuous}:
    Fix $j$, $\mathbbm{p}^\dagger \in \mathcal{S}$, and an arbitrary sequence $\mathbbm{p}^t\in\mathcal{S}$ with $\mathrm{TV}(\mathbbm{p}^t,\mathbbm{p}^\dagger)\to 0$. We show $\mathrm{TV}(\Phi_j\mathbbm{p}^t,\Phi_j\mathbbm{p}^\dagger)\to 0$. 
    For notation simplicity, write
    \[
    a^t(x):=\sum_{m:\,m_j=0}\mathbbm{p}^t(x,m),
    \qquad 
    a^\dagger(x):=\sum_{m:\,m_j=0}\mathbbm{p}^\dagger(x,m),
    \]
    so that, by Definition~\ref{def:mice} (i) of MICE, $\mathbbm{p}^t_{j}(x_j\mid x_{-j},M_j=0)=a^t(x)/\int a^t\,d\mu_j(x_j)$.
    Under positivity, $\int a^\dagger(x)\,d\mu_j(x_j) \ge \mathbbm{p}^\dagger_{-j}(x_{-j},0)=\mathbbm{p}_{0,-j}(x_{-j},0)>0$ for $\mu_{-j}$-a.e.\ $x_{-j}$. Patterns with $m_j=0$ are not changed by $\Phi_j$, so it suffices to consider $m_j=1$. For such $m$,
    \begin{align*}
        &\quad\int\left|(\Phi_j\mathbbm{p}^t)(x,m)-(\Phi_j\mathbbm{p}^\dagger)(x,m)\right|\,d\mu(x)\\
        &=\int\bigl|\mathbbm{p}^t_{j}(x_j\mid x_{-j},M_j=0)\,\mathbbm{p}^{t}_{-j}(x_{-j},m) - \mathbbm{p}^\dagger_j(x_j\mid x_{-j},M_j=0)\,\mathbbm{p}^\dagger_{-j}(x_{-j},m)\bigr|\,d\mu(x)\\
        &{\le}\int \mathbbm{p}^t_{j}(x_j\mid x_{-j},M_j=0)\bigl|\mathbbm{p}^{t}_{-j}(x_{-j},m)-\mathbbm{p}^\dagger_{-j}(x_{-j},m)\bigr|\,d\mu(x)\\
        &\qquad+\int\mathbbm{p}^\dagger_{-j}(x_{-j},m)\bigl|\mathbbm{p}^t_{j}(x_j\mid x_{-j},M_j=0)-\mathbbm{p}^\dagger_j(x_j\mid x_{-j},M_j=0)\bigr|\,d\mu(x)\\
        &{=}\int\bigl|\mathbbm{p}^{t}_{-j}(x_{-j},m)-\mathbbm{p}^\dagger_{-j}(x_{-j},m)\bigr|\,d\mu_{-j}(x_{-j})\\
        &\qquad+\int\mathbbm{p}^\dagger_{-j}(x_{-j},m)\Bigl[\int\bigl|\mathbbm{p}^t_{j}(x_j\mid x_{-j},M_j=0)-\mathbbm{p}^\dagger_j(x_j\mid x_{-j},M_j=0)\bigr|\,d\mu_j(x_j)\Bigr]d\mu_{-j}(x_{-j}). \numberthis\label{eq:phi-j-bound}
    \end{align*}
    Since $\int a\,d\mu_j(x_j)>0$,
    \begin{align*}
        &\quad\int\bigl|\mathbbm{p}^t_{j}(x_j\mid x_{-j},M_j=0)-\mathbbm{p}^\dagger_j(x_j\mid x_{-j},M_j=0)\bigr|\,d\mu_j(x_j)\\
        &=\int\Bigl|\frac{a^t(x)}{\int a^t\,d\mu_j}-\frac{a^\dagger(x)}{\int a\,d\mu_j}\Bigr|\,d\mu_j(x_j)\\
        &\le\int\Bigl|\frac{a^t(x)}{\int a^t\,d\mu_j}-\frac{a^t(x)}{\int a^\dagger\,d\mu_j}\Bigr|\,d\mu_j(x_j)+\frac{\int|a^t-a^\dagger|\,d\mu_j}{\int a^\dagger\,d\mu_j}\\
        &=\frac{\bigl|\int a^\dagger\,d\mu_j-\int a^t\,d\mu_j\bigr|+\int|a^t-a^\dagger|\,d\mu_j}{\int a^\dagger\,d\mu_j}
        \;\le\;\frac{2\int|a^t-a^\dagger|\,d\mu_j}{\int a^\dagger\,d\mu_j}.
    \end{align*}
    Plugging it back to \eqref{eq:phi-j-bound} gives
    \begin{align*}
        &\quad\int\left|(\Phi_j\mathbbm{p}^t)(x,m)-(\Phi_j\mathbbm{p}^\dagger)(x,m)\right|\,d\mu(x)\\
        &{\le}\int\bigl|\mathbbm{p}^t(x,m)-\mathbbm{p}^\dagger(x,m)\bigr|\,d\mu(x)+\int\mathbbm{p}^\dagger_{-j}(x_{-j},m)\,\varepsilon_n(x_{-j})\,d\mu_{-j}(x_{-j}),
    \end{align*}
    where
    \[
    \varepsilon_n(x_{-j}):=\min\Bigl\{2,\ \frac{2\int|a^t(x)-a^\dagger(x)|\,d\mu_j(x_j)}{\int a^\dagger(x)\,d\mu_j(x_j)}\Bigr\}.
    \]
    $\mathbbm{p}^t \to \mathbbm{p}^\dagger$ so the first term in \eqref{eq:phi-j-bound} vanishes. The second term also vanishes as 
    \[
    \int \int \left| a^t - a^\dagger \right| d\mu_j d\mu_{-j} \leq 2 \mathrm{TV}(\mathbbm{p}^t, \mathbbm{p}^\dagger) \to 0.
    \]
    So every subsequence has a further subsequence along which $\varepsilon_t \to 0$ a same point in $\mu_{-j}$ a.e. sense. Further, $\varepsilon_t \leq 2$ and 
    $\int\mathbbm{p}^\dagger_{-j}(x_{-j},m)\,\varepsilon_n(x_{-j})\,d\mu_{-j}(x_{-j}) \leq 1$. Dominated convergence theorem gives $\int\mathbbm{p}^\dagger_{-j}(x_{-j},m)\,\varepsilon^t(x_{-j})\,d\mu_{-j}(x_{-j}) \to 0$ as $t \to \infty$. Hence $\mathrm{TV}(\mathbbm{p}^t, \mathbbm{p}^\dagger) \to 0$, $\Phi_j$ and $\Phi$ are both continuous.

    \medskip\noindent\textbf{$\mathbf{\mathcal{H}_{\mathbbm{p}}(M \mid X)}$ is continuous}:
    Let $\mathbbm{p}^t\in\mathcal{S}$ be an arbitrary sequence and $\mathbbm{p}^\dagger \in \mathcal{S}$ with $\mathrm{TV}(\mathbbm{p}^t,\; \mathbbm{p}^\dagger) \to 0$.
    We will show $\mathcal{H}_{\mathbbm{p}^t}(M \mid X) \to \mathcal{H}_{\mathbbm{p}^\dagger}(M \mid X)$.
    Denote
    \[
        \mathcal{H}_{\mathbbm{p}}(M\mid X)=\sum_m\int f_{\mathbbm{p}}(x,m)\,d\mu(x),\qquad
        f_{\mathbbm{p}}(x,m):=-\mathbbm{p}(x,m)\log\frac{\mathbbm{p}(x,m)}{\sum_{m'} \mathbbm{p}(x, m')},
    \]
    with $f_{\mathbbm{p}}(x,m)=0$ where $\mathbbm{p}(x,m)=0$.
    Observe for any $t$,
    \[
    0\;\le\; f_{\mathbbm{p}^t}(x,m)
    \;\leq \;
    \frac{1}{e}
     \sum_{m'} \mathbbm{p}^t(x,m')
    \]
    as $0\le\mathbbm{p}^t(x,m)\le\sum_{m'}\mathbbm{p}^t(x,m')$ and the function $(a,b)\mapsto-a\log(a/b)$ takes values in $[0,b/e]$ on $\{0\le a\le b\}$ (by $-u\log u \leq 1/e$ for $u \in [0,1]$).
    
    Since $\mathrm{TV}(\mathbbm{p}^t,\mathbbm{p}^\dagger)\to0$, every subsequence of $(\mathbbm{p}^t)_{t\ge0}$ has a further subsequence along which $\mathbbm{p}^t(x,m)\to\mathbbm{p}^\dagger(x,m)$ for every $m$ and $\mu$-a.e.\ $x$. Along it 
    \begin{align*}
        f_{\mathbbm{p}^t}(x,m) \to f_{\mathbbm{p}^\dagger}(x,m) \qquad \mu-a.e. \quad \text{ and }\\
        \frac1e \sum_{m'} \mathbbm{p}^t(x,m') \to \frac1e \sum_{m'} \mathbbm{p}^\dagger(x,m') \qquad \mu-a.e.
    \end{align*} with
    $\int\frac1e \sum_{m'} \mathbbm{p}^t(x,m')\,d\mu(x)=\int\frac1e \sum_{m'} \mathbbm{p}^\dagger(x,m')\,d\mu(x) = \frac{1}{e}$.
    By the generalized dominated convergence theorem, summed over the finitely many $m$,
    $\mathcal{H}_{\mathbbm{p}^t}(M \mid X) \to \mathcal{H}_{\mathbbm{p}^\dagger}(M \mid X)$ along this further subsequence. As the limit is the same for every subsequence, the convergence holds along the whole sequence.
\end{proof}

\medskip

\main*

\begin{proof}
    To highlight the change in the underlying $\mathbbm{p}$, write 
    $\mathcal{H}(\mathbbm{p}):=\mathcal{H}_{\mathbbm{p}}(M\mid X)$ in this proof.
    Let 
    \[
    \Delta \mathcal{H}(\mathbbm{p}):=\mathcal{H}(\Phi\mathbbm{p})-\mathcal{H}(\mathbbm{p})
    \] denote the conditional entropy gain of one iteration.
    $t \mapsto \mathcal{H}(\mathbbm{p}^t)$ is a bounded non-decreasing function as $|M| \leq 2^d$ implies $0 \leq \mathcal{H}(\mathbbm{p}) \leq d \log 2$. Hence it converges and $\lim_t \Delta \mathcal{H}(\mathbbm{p}^t) = 0$.
    By precompactness of sequence $(\mathbbm{p}^t)_{t\ge0}$ and completeness of the space there is some subsequence with $\mathrm{TV}(\mathbbm{p}^{t_k},\; \mathbbm{p}^{\dagger}) \to 0$ converging to a cluster point $\mathbbm{p}^{\dagger} \in \mathcal{S}$.
    $\Delta \mathcal{H}$ is continuous as $\mathcal{H}$ and $\Phi$ are continuous by Lemma \ref{lem:continuity}, so 
    $\lim_{t \to \infty} \Delta \mathcal{H}(\mathbbm{p}^{t_k}) = \Delta \mathcal{H}(\mathbbm{p}^{\dagger})$.
    As $\mathbbm{p}^\dagger$ is a cluster point, 
    \[
    0 = 
    \mathcal{H}(\Phi\mathbbm{p}^\dagger)-\mathcal{H}(\mathbbm{p}^{\dagger}) = \sum_{j=1}^d \left( \mathcal{H}(\Phi_j \mathbbm{p}^{\dagger}_{j-1}) - \mathcal{H}(\mathbbm{p}^{\dagger}_{j-1}) \right),
    \]
    implying $\Phi_j \mathbbm{p}^\dagger_j = \mathbbm{p}^\dagger_j$ for all $j$ and hence $\Phi \mathbbm{p}^\dagger = \mathbbm{p}^\dagger$ by Lemma~\ref{lem:Phicomp}. So $\mathbbm{p}^\dagger$ is also a fixed point of $\Phi$.

    By Proposition~\ref{prop:fixed} the fixed point $\mathbbm{p}_\star$ is $\mu$-a.e unique. So $\mathbbm{p}_\star = \mathbbm{p}^\dagger$. Hence by proof of contradiction it follows that the whole sequence must converge: $\mathrm{TV}(\mathbbm{p}^t, \; \mathbbm{p}_\star) \to 0$ as $t \to \infty$.
\end{proof}

\medskip

\begin{lemma}\label{lem:kernelcompact}
    Suppose that
    \begin{enumerate}
    \item[(i)] for every $j$, the set of functions $x\mapsto\mathbbm{p}^t_{j-1}(x_j\mid x_{-j},M_j=0)$, $t\ge1$, is relatively compact in $L^1(\mu)$;
    \item[(ii)] there are measurable $h_j:\mathcal{X}_j\to[0,\infty)$ with $\int h_j\,d\mu_j>0$ such that, for all $j$ and $t\ge1$,
    \[
    \mathbbm{p}^t_{j-1}(x_j\mid x_{-j},M_j=0)\ge h_j(x_j)\qquad\text{for $\mu$-a.e.\ }x .
    \]
    \end{enumerate}
    Then $(\mathbbm{p}^t)_{t\ge0}$ is precompact.
\end{lemma}

\begin{proof}[Proof of Lemma~\ref{lem:kernelcompact}]

Let $A:=\{\mathbbm{p}^t:t\ge0\}$ and let $\bar A$ be its closure in $(\mathcal{S},\mathrm{TV})$. We show that $\bar A$ is complete and totally bounded. Then $\bar A$ is compact \cite[Theorem~45.1]{munkres2000}, that is, $(\mathbbm{p}^t)_{t\ge0}$ is precompact. Completeness holds because $\bar A$ is a closed subset of $(\mathcal{S},\mathrm{TV})$, which is complete by Lemma~\ref{lem:complete_space}. For total boundedness, we approximate $\mathbbm{p}^t$ by a density $\mathbbm{p}^{t,n}$ that depends on $t$ only through the kernels of the last $n$ iterations. Denote $B_n:=\{\mathbbm{p}^{t,n}:t\ge n\}$:

Write $K^t_j(x_j\mid x_{-j}):=\mathbbm{p}^t_{j-1}(x_j\mid x_{-j},M_j=0)$. For $f\in\mathcal{S}$ let
\[
(T^t_jf)(x,m):=\begin{cases}K^t_j(x_j\mid x_{-j})\,f_{-j}(x_{-j},m),&m_j=1,\\ f(x,m),&m_j=0,\end{cases}
\qquad T^t:=T^t_d\circ\dots\circ T^t_1 .
\]
Then $T^tf\in\mathcal{S}$. Different from $\Phi$, which computes the kernels from its argument, $T^t$ uses the kernels of the MICE iterates for every $f$. 

For $1\le n\le t$, define $\mathbbm{p}^{t,n}$ by replacing $\mathbbm{p}^{t-n}$ with $\mathbbm{p}^0$:
\[
\mathbbm{p}^t=T^t\circ\dots\circ T^{t-n+1}\,\mathbbm{p}^{t-n},\qquad
\mathbbm{p}^{t,n}:=T^t\circ\dots\circ T^{t-n+1}\,\mathbbm{p}^0 .
\]

\medskip\noindent\textbf{Step 1}.
Let $\varepsilon:=\prod_{j=1}^d\int h_j\,d\mu_j$. By (ii), $0<\int h_j\,d\mu_j\le1$, so $\varepsilon\in(0,1]$. We show that, for all $s\ge1$ and $f,g\in\mathcal{S}$,
\begin{equation}\label{eq:contraction}
\|T^sf-T^sg\|_1\le(1-\varepsilon)\,\|f-g\|_1 .
\end{equation}
Applying \eqref{eq:contraction} $n$ times, with $s=t,\dots,t-n+1$, then gives
\[
\|\mathbbm{p}^t-\mathbbm{p}^{t,n}\|_1\le(1-\varepsilon)^n\,\|\mathbbm{p}^{t-n}-\mathbbm{p}^0\|_1\le2(1-\varepsilon)^n .
\]
To prove \eqref{eq:contraction}, fix $s$ and $m$. Composing the steps $j$ with $m_j=1$ gives
\begin{align*}
(T^sf)(x,m)&=\int R(x,\tilde x)\,f(\tilde x,m)\,d\mu(\tilde x^{(\bar m)}),\qquad \tilde x^{(m)}=x^{(m)},\\
R(x,\tilde x)&:=\prod_{j:\,m_j=1}K^s_j(x_j\mid x_1,\dots,x_{j-1},\tilde x_{j+1},\dots,\tilde x_d)\ \overset{\text{(ii)}}{\ge}\ \prod_{j:\,m_j=1}h_j(x_j),
\end{align*}
and $\int R(x,\tilde x)\,d\mu(x^{(\bar m)})=1$. Moreover, $\int(f-g)(\tilde x,m)\,d\mu(\tilde x^{(\bar m)})=0$, because $f,g\in\mathcal{S}$ have the same observed-data law. Hence
\begin{align*}
\int|T^sf-T^sg|(x,m)\,d\mu(x)
&=\int\Bigl|\int\Bigl[R(x,\tilde x)-\prod_{j:\,m_j=1}h_j(x_j)\Bigr](f-g)(\tilde x,m)\,d\mu(\tilde x^{(\bar m)})\Bigr|\,d\mu(x)\\
&\le\int\Bigl\{\int\Bigl[R(x,\tilde x)-\prod_{j:\,m_j=1}h_j(x_j)\Bigr]d\mu(x^{(\bar m)})\Bigr\}\,|f-g|(\tilde x,m)\,d\mu(\tilde x)\\
&=\Bigl(1-\prod_{j:\,m_j=1}\int h_j\,d\mu_j\Bigr)\int|f-g|(x,m)\,d\mu(x)\\
&\le(1-\varepsilon)\int|f-g|(x,m)\,d\mu(x).
\end{align*}
Summing over $m$ gives \eqref{eq:contraction}.

\medskip\noindent\textbf{Step 2}.
Fix $n$ and let $(\mathbbm{p}^{t_k,n})_k$ be a sequence in $B_n$. By (i), there is a subsequence, not relabelled, along which each of the $nd$ kernels $K^{t_k-i}_j$, $0\le i<n$, $1\le j\le d$, converges in $L^1(\mu)$. Since $\mathbbm{p}^{t_k,n}$ is obtained from the fixed density $\mathbbm{p}^0$ by the corresponding $nd$ maps $T^{t_k-i}_j$, it suffices to show that each map preserves convergence. Let $K_k$ be kernels for $x_j$ with $K_k\to K$ in $L^1(\mu)$, and let $f_k\to f$ in $\mathcal{S}$. Then $K\ge0$ and $\int K\,d\mu_j=1$ $\mu$-a.e. Let $T_k$ and $T$ be the maps defined as $T^t_j$, with $K_k$ and $K$ in place of $K^t_j$. Then
\begin{align*}
\|T_kf_k-Tf\|_1
&\le\|T_kf_k-T_kf\|_1+\|T_kf-Tf\|_1\\
&\le\|f_k-f\|_1+\sum_{m:\,m_j=1}\int\Bigl(\int|K_k-K|\,d\mu_j\Bigr)f_{-j}(x_{-j},m)\,d\mu_{-j}(x_{-j})\ \longrightarrow\ 0 .
\end{align*}
The last term vanishes by dominated convergence: the inner integral is at most $2$ and tends to $0$ in $L^1(\mu_{-j})$, hence in measure, and $f_{-j}(\cdot,m)$ is integrable. So $(\mathbbm{p}^{t_k,n})_k$ has a subsequence that converges in $\mathcal{S}$, and $B_n$ is precompact.

\medskip\noindent\textbf{Step 3}.
Let $\eta>0$ and choose $n$ with $2(1-\varepsilon)^n\le\eta$. By Step 2, $B_n$ is totally bounded, so there are $f_1,\dots,f_N\in\mathcal{S}$ with $\min_i\|\mathbbm{p}^{t,n}-f_i\|_1\le\eta$ for all $t\ge n$. By Step 1,
\[
\min_{1\le i\le N}\|\mathbbm{p}^t-f_i\|_1\le\|\mathbbm{p}^t-\mathbbm{p}^{t,n}\|_1+\min_{1\le i\le N}\|\mathbbm{p}^{t,n}-f_i\|_1\le2\eta\qquad\text{for all }t\ge n .
\]
So the closed balls of radius $2\eta$ around $\mathbbm{p}^0,\dots,\mathbbm{p}^{n-1},f_1,\dots,f_N$ cover $A$. Their union is closed, so they also cover $\bar A$. Since $\eta$ is arbitrary, $\bar A$ is totally bounded.
\end{proof}

\medskip

\precompact*

\begin{proof}[Proof of Proposition~\ref{prop:precompact}]
We prove by verifying (i) and (ii) of Lemma~\ref{lem:kernelcompact}:
(C1) implies (ii) directly. 
For (i), fix $j$. By the upper bound in (C1) and by (C2), $\{K^t_j:t\ge1\}$ is a uniformly bounded and equicontinuous family of real-valued functions on the compact metric space $(\mathcal{X},\rho)$. By the Arzel\`a--Ascoli theorem \cite{munkres2000}, every sequence in it has a subsequence $(K^{t_k}_j)_k$ that converges uniformly to some function $K$. Since $\mu$ is a probability measure,
\[
\|K^{t_k}_j-K\|_1=\int|K^{t_k}_j-K|\,d\mu\le\sup_{x\in\mathcal{X}}|K^{t_k}_j-K|(x)\longrightarrow 0,
\]
proving (ii).
\end{proof}

\end{document}